\documentclass[
 reprint,
 amsmath,amssymb,
 aps,prb
]{revtex4-2}

\usepackage{graphicx}
\usepackage{dcolumn}
\usepackage{bm}

\begin{document}

\preprint{APS/123-QED}

\title{Non-Hermitian phase transition and critical phenomena in the $\mathbb{Z}_N$ chain}

\author{D. C. Liu}
\email{dongchang.liu@anu.edu.au}

\author{Murray T. Batchelor}
\email{murray.batchelor@anu.edu.au}
\affiliation{Mathematical Sciences Institute, Australian National University, ACT2601 Canberra, Australia}

\date{\today}

\begin{abstract}
We study the non-Hermitian $\mathbb{Z}_N$ clock chain of Baxter and Fendley under periodic boundary conditions. By calculating the ground-state energy, energy gap, fidelity susceptibility,  order parameter and entanglement entropy, we characterize the phase transitions for $N=3$ and $4$. The self-dual point lies inside an extended critical phase that separates the $\mathbb{Z}_N$ ordered and disordered phases. This differs from the open chain and the Hermitian clock chain, where the self-dual point is a transition point. For $N=3$, an additional critical phase occurs at negative coupling, with a corresponding critical limit for general odd $N$ as the coupling $\lambda\to-\infty$. In the critical phases, the neutral gaps and real parts of charged gaps close as \(1/L\), while the imaginary parts of charged excitation energies approach finite limits. The correlations decay algebraically with continuously varying exponents, and the effective central charge is $c\approx1$. The transition exponents are consistent with $z=1/2$, $\nu=1$, and $\alpha=1/2$. The resulting critical behavior differs from that of the Hermitian chain. It agrees with a Pokrovsky-Talapov transition in which space and imaginary time are interchanged.
\end{abstract}

\maketitle

\section{Introduction}
Quantum $\mathbb{Z}_N$ clock chains generalize the transverse-field Ising chain to $N$ states and play a central role in condensed matter and statistical physics~\cite{FradkinKadanoff1980,SolyomPfeuty1981,Wu1982,OrtizCobaneraNussinov2012}.
In one dimension, Hermitian clock chains exhibit an intermediate Berezinskii-Kosterlitz-Thouless (BKT) critical phase for $N\ge5$~\cite{OrtizCobaneraNussinov2012,SunVekuaCobaneraOrtiz2019} and self-dual Fateev-Zamolodchikov parafermionic critical points~\cite{FateevZamolodchikov1982,ZamolodchikovFateev1985}.
Chiral couplings give rise to incommensurate floating phases and chiral transitions~\cite{HowesKadanoffDenNijs1983,FendleySenguptaSachdev2004,Zhuang2015,ChepigaMila2019}, and these systems can also host parafermionic edge zero modes~\cite{Fendley2012,Jermyn2014}.
Chiral clock chains also describe the melting of density wave order in arrays of Rydberg atoms~\cite{Bernien2017,Keesling2019,Samajdar2018,Whitsitt2018,ChepigaMila2021}.
Through the correspondence between quantum and classical models, these chains arise as anisotropic limits of two-dimensional classical clock and chiral Potts models~\cite{Kogut1979,Jose1977,Elitzur1979,Ostlund1981,Huse1981,HuseFisher1984,AuYang1987,BaxterPerkAuYang1988}.
Their two-dimensional quantum counterparts exhibit emergent $U(1)$ symmetry at criticality and a crossover to $\mathbb{Z}_N$ order governed by a dangerously irrelevant operator~\cite{Oshikawa2000,LouSandvikBalents2007,ShaoGuoSandvik2020,PatilShaoSandvik2021}.
The $N=2$ Ising chain maps directly onto free fermions~\cite{SchultzMattisLieb1964,Pfeuty1970}, whereas the Fradkin-Kadanoff transformation maps Hermitian $\mathbb{Z}_N$ clock chains with $N\ge3$ to interacting parafermions~\cite{FradkinKadanoff1980,Fendley2012,Fendley2014}.
As a result, the Hermitian chains with $N\ge3$ generally lack a description in terms of free quasiparticles.

Omitting the Hermitian conjugate terms yields a non-Hermitian $\mathbb{Z}_N$ Hamiltonian that arises in a special limit of the $\tau_2$ model underlying the integrable chiral Potts model~\cite{BazhanovStroganov1990,BaxterBazhanovPerk1990,AuYangPerk2016}.
Baxter showed that the exact spectrum of this Hamiltonian is built from independent energy levels~\cite{Baxter1989PLA,Baxter1989JSP}.
Fendley constructed shift operators that obey a $\mathbb{Z}_N$ generalization of the Clifford algebra, yielding an exact solution in terms of free parafermions under open boundary conditions (OBC)~\cite{Fendley2014,Baxter2014,AuYangPerk2014}.
The Baxter-Fendley chain is the simplest non-Hermitian generalization of the Ising chain with $\mathcal{PT}$ symmetry~\cite{HenryBatchelor2023,BatchelorHenryLu2023}.
Its algebraic structure extends to multispin chains with free parafermions~\cite{AlcarazPimenta2020a,AlcarazPimenta2021} and is related to broader families of systems with hidden free fermions~\cite{Fendley2019,ElmanChapmanFlammia2021}.
Under OBC, the critical point at $\lambda=1$ has anisotropic correlation-length exponents $\nu_\parallel=1$ and $\nu_\perp=2/N$ and a specific-heat exponent $\alpha=1-2/N$~\cite{AlcarazBatchelorLiu2017}.

The exact solution makes the Baxter-Fendley chain a model for studying non-Hermitian quantum phase transitions and criticality~\cite{AshidaGongUeda2020,Kawabata2019}.
In spin-$1/2$ Ising, XY, and XXZ chains, non-Hermiticity can arise from complex fields, complex anisotropies, or nonreciprocal couplings.
Examples of the resulting critical phenomena include Yang-Lee edge singularities described by nonunitary conformal field theories and transitions in which $\mathcal{PT}$ symmetry breaks at exceptional points.
Other effects include dissipative Tomonaga-Luttinger liquids, many-body skin effects, and unconventional scaling of biorthogonal entanglement and fidelity~\cite{vonGehlen1991,CastroAlvaredoFring2009,AshidaFurukawaUeda2017,ChangYouWenRyu2020,Tzeng2021,Yamamoto2022,KawabataShiozakiRyu2022,Lu2024,Yu2025}.
The $\mathbb{Z}_N$ Baxter-Fendley chain exhibits complex excitation spectra~\cite{AlcarazBatchelorLiu2017} and exceptional points~\cite{HenryBatchelor2023}.
The bulk phase transitions and critical exponents also depend strongly on boundary conditions, contrary to standard expectations for Hermitian chains~\cite{AlcarazBatchelor2018,FengChen2026}.

For $N\ge3$, imposing periodic boundary conditions (PBC) breaks the factorization of the spectrum into free parafermion levels, which persists in the Ising chain~\cite{AlcarazBatchelor2018,LiLiuBatchelor2026}.
The ground-state energy per site, its leading corrections at finite size, and the gap and specific-heat exponents differ markedly from their OBC counterparts~\cite{AlcarazBatchelor2018}.
At the self-dual point $\lambda=1$, a configuration space analysis attributed this boundary sensitivity to a boundaryless non-Hermitian skin effect~\cite{FengChen2026}.
A formulation based on matching polynomials established Yang-Baxter integrability for the periodic chain and derived its complete spectrum at finite size by fusion at a root of unity~\cite{LiLiuBatchelor2026}.
The latter work also proved the duality relation $E_0(\lambda)=\lambda E_0(1/\lambda)$ in the neutral sector and identified two reciprocal candidate critical couplings away from the self-dual point for $N=3$~\cite{LiLiuBatchelor2026}.
The full phase diagram of the periodic chain for $N\ge3$, including the nature of its phases and the universality classes of its transitions, remains to be established.

We investigate the periodic chain for $N=3$ and $N=4$ numerically for chains up to $96$ from the view of the ground-state energy and excitation, the fidelity susceptibility, correlation functions, and entanglement entropy.
The self-dual point $\lambda=1$ lies inside the extended critical phase that separates the $\mathbb{Z}_N$ ordered phase from the disordered phase.
For odd $N$, a second critical phase occurs at negative $\lambda$ and can be understood from the Hamiltonian in the limit $\lambda\to-\infty$.
In both critical phases, the gaps close as $1/L$, the effective central charge is $c\approx1$, and the correlations decay algebraically with continuously varying exponents.
For both values of $N$, the transition exponents are consistent with $z=1/2$, $\nu=1$, and $\alpha=1/2$, which distinguish these transitions from the universality classes of the Hermitian $\mathbb{Z}_N$ chain and from BKT transitions.
The exponents instead agree with those of a Pokrovsky-Talapov transition~\cite{PokrovskyTalapov1979,Schulz1980} in which space and imaginary time are interchanged.
Section~\ref{sec:model} introduces the model, its symmetries and duality, and the numerical method.
The following section presents the phase diagram, characterizes the two critical phases, and analyzes the critical exponents.
The conclusion summarizes the results and discusses the remaining open questions.

\section{Model and numerical methods}
\label{sec:model}
Under periodic boundary conditions, the non-Hermitian Baxter-Fendley $\mathbb{Z}_N$ clock chain~\cite{Baxter1989PLA,Baxter1989JSP,Fendley2014} has Hamiltonian
\begin{equation}
  H(\lambda) = -\sum_{j=1}^{L} Z_j\,Z_{j+1}^{\dagger} - \lambda \sum_{j=1}^{L} X_j ,\qquad Z_{L+1}\equiv Z_1 .
  \label{eq:H}
\end{equation}
Here $Z_j$ and $X_j$ are $N$-dimensional clock operators that satisfy $Z^N=X^N=1$ and $ZX=\omega\,XZ$ with $\omega=e^{2\pi i/N}$.
Without the Hermitian conjugate terms, $H\neq H^{\dagger}$ for $N\ge 3$ and the spectrum is generally complex.
Under OBC, the spectrum is that of free parafermions, and the only critical point at positive coupling is the self-dual point $\lambda=1$.
The exponents there obey anisotropic scaling relations of the same form as in the superintegrable chiral Potts model~\cite{AlcarazBatchelorLiu2017,Baxter1988superintegrable,AlbertiniMcCoyPerkTang1989}.
The periodic boundary condition prevents the spectrum from factorizing into free parafermion levels~\cite{AlcarazBatchelor2018,LiLiuBatchelor2026}.

Under PBC, the model has lattice translation symmetry and a $\mathbb{Z}_N$ symmetry generated by $\mathcal{Q}=\prod_{j=1}^{L}X_j$.
Since $\mathcal{Q}^N=1$, its eigenvalues are $\omega^{q}$ with $\omega=e^{2\pi i/N}$, and $q\in\{0,1,\dots,N-1\}$ labels the charge sectors.
As in the chiral clock model~\cite{Ostlund1981,Huse1981,HowesKadanoffDenNijs1983}, the non-Hermitian chain lacks the individual charge conjugation and spatial reflection symmetries of the Hermitian clock model.
In the basis where $X_j$ is diagonal, charge conjugation $\mathcal{C}$ and spatial reflection $\mathcal{P}$ act as $\mathcal{C}H\mathcal{C}^{-1}=H^{\dagger}$ and $\mathcal{P}H\mathcal{P}^{-1}=H^{T}$.
The first relation establishes that $H$ is pseudo-Hermitian~\cite{Mostafazadeh2002}, and together the two relations imply that $H$ commutes with the antiunitary operator $\mathcal{P}\mathcal{C}\mathcal{K}$.
The operator $\mathcal{K}$ denotes complex conjugation in the basis where $X_j$ is diagonal.
This generalized $\mathcal{PT}$ symmetry ensures that the eigenvalues are either real or occur in complex-conjugate pairs~\cite{BenderBoettcher1998}.
Both $\mathcal{C}$ and $\mathcal{P}\mathcal{C}\mathcal{K}$ map the sector $q$ to $-q$, so the spectra of the sectors $q$ and $N-q$ are complex conjugates and the $q=0$ sector is self-conjugate.

For even $N$, the unitary operator $V=\prod_{j}Z_j^{N/2}$ commutes with the bond term and satisfies $VX_jV^{\dagger}=-X_j$, which yields $VH(\lambda)V^{\dagger}=H(-\lambda)$.
Since $V\mathcal{Q}V^{\dagger}=(-1)^{L}\mathcal{Q}$, the spectra of $H(\lambda)$ and $H(-\lambda)$ coincide in each charge sector $q$ on chains of even length.
For odd $N$, no such transformation relates the two signs of $\lambda$, and the regime $\lambda<0$ must be studied separately.

The chain is also self-dual under the Kramers-Wannier (KW) transformation~\cite{KramersWannier1941,FradkinKadanoff1980,CobaneraOrtizNussinov2011}.
The dual operators obey the same algebra as $X_j$ and $Z_j$ and are defined by
\begin{equation}
  \tilde X_{j+\frac12}\equiv Z_jZ_{j+1}^{\dagger},\qquad \tilde Z_{j+\frac12}\equiv\prod_{k\le j}X_k^{\dagger},
  \label{eq:dualops}
\end{equation}
so $X_j=\tilde Z_{j-\frac12}\tilde Z_{j+\frac12}^{\dagger}$. The Hamiltonian in the dual operators therefore satisfies
\begin{equation}
  H(\lambda)=\lambda\,\tilde H(1/\lambda),
  \label{eq:KW}
\end{equation}
where $\tilde H$ has the form~\eqref{eq:H} in the dual operators.
On the periodic chain, Eq.~\eqref{eq:KW} is exact within the neutral sector $q=0$, where the levels satisfy $E(\lambda)=\lambda E(1/\lambda)$~\cite{LiLiuBatchelor2026}.
The transformation relating the corresponding eigenstates is independent of $\lambda$ and thus preserves overlaps between eigenstates at different couplings.
The duality maps sectors with $q\neq0$ to sectors with twisted boundary conditions, so charged excitations are not self-dual~\cite{CobaneraOrtizNussinov2011,LiLiuBatchelor2026}.
For $\lambda>0$, duality maps the ground state to the ground state and gives $e_0(\lambda)=\lambda\,e_0(1/\lambda)$ for the energy per site $e_0=E_0/L$.
It exchanges the ordered and disordered phases, pairing a transition at $\lambda_-<1$ with a transition at $\lambda_+=1/\lambda_-$ in the same universality class.
For $\lambda<0$, the negative prefactor in Eq.~\eqref{eq:KW} reverses the ordering by real part, pairing the ground state at $\lambda$ with the level of largest real part at $1/\lambda$.
The duality thus places no constraint on the ground state for odd $N$, while for even $N$ the transformation $V$ relates negative and positive couplings.

For a non-Hermitian Hamiltonian, we follow the convention of defining the ground state as the eigenstate whose energy has the smallest real part.
We consider only even lengths $L$, for which the ground state lies in the $q=0$ sector and has real, nondegenerate energy.
For odd $L$ and $\lambda<0$, the lowest levels of the $q=0$ sector can form a complex-conjugate pair.
We compute the right ground state $|R\rangle$ with a non-Hermitian DMRG algorithm that updates two sites at a time directly in the $q=0$ sector~\cite{White1992,schollwock2011dmrg,fishman2022itensor,Yamamoto2022}.
The matrix product state (MPS) has open boundary conditions, and its tensors carry $\mathbb{Z}_N$ quantum numbers to impose $q=0$ exactly.
The periodic boundary condition enters only through the matrix product operator (MPO), which explicitly includes the closing bond $-Z_LZ_1^{\dagger}$.
An MPO of bond dimension $4$ represents the Hamiltonian~\eqref{eq:H} exactly as $H=W_1W_2\cdots W_L$, with
\begin{widetext}
\begin{equation}
  W_1=\begin{pmatrix} I & -Z & -Z^{\dagger} & -\lambda X\end{pmatrix},\quad
  W_{1<j<L}=\begin{pmatrix}
     I & -Z & 0 & -\lambda X\\
     0 & 0 & 0 & Z^{\dagger}\\
     0 & 0 & I & 0\\
     0 & 0 & 0 & I
  \end{pmatrix},\quad
  W_L=\begin{pmatrix} -\lambda X\\ Z^{\dagger}\\ Z\\ I\end{pmatrix},
  \label{eq:mpo}
\end{equation}
\end{widetext}
where the operators in $W_j$ act on site $j$.
In addition to the two identity channels, the MPO has a second channel that carries the open bond $Z_j$ between nearest neighbors until $Z_{j+1}^{\dagger}$ closes it.
The third channel carries the boundary operator $Z_1^{\dagger}$ along the chain until the operator $Z_L$ closes the bond.
At each update, we solve the projected non-Hermitian eigenproblem with an Arnoldi method that targets the eigenvalue with the smallest real part.
Since $\mathcal{C}H\mathcal{C}^{-1}=H^{\dagger}$ and the ground-state energy is real, the corresponding left eigenstate is $|L\rangle=\mathcal{C}|R\rangle$.
The operation $\mathcal{C}$ relabels the local states of the MPS, and we use the resulting left eigenstate to define biorthogonal expectation values as $\langle O\rangle=\langle L|O|R\rangle/\langle L|R\rangle$~\cite{Brody2014}.
 In our DMRG calculations, we kept up to $m = 300$ states and performed at most 30 sweeps. The resulting DMRG ground-state energies agree with those obtained from the exact spectral equations of the periodic chain~\cite{LiLiuBatchelor2026}, and the DMRG observables agree with exact diagonalization for small systems.

\section{Phase diagram and phase transitions}
\begin{figure*}
    \centering
    \includegraphics[width=0.9\linewidth]{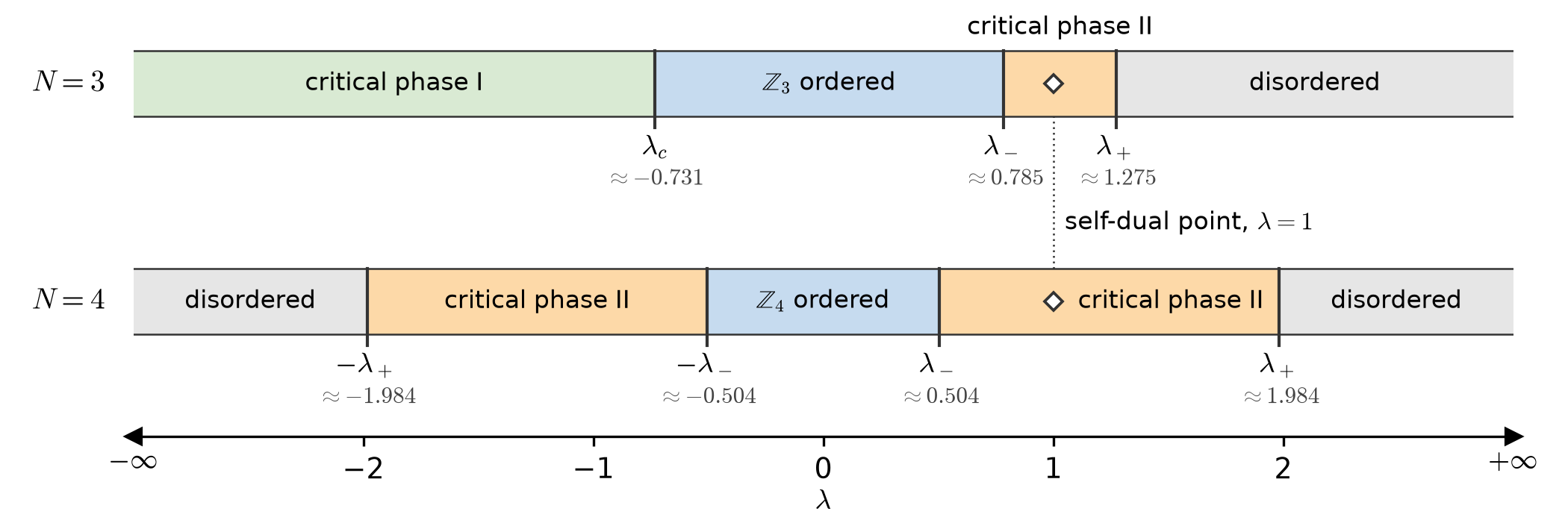}
    \caption{Phase diagram of the periodic chain as a function of $\lambda$ for $N=3$ (top) and $N=4$ (bottom). The vertical bars show the transition points, and the diamonds mark the self-dual point $\lambda=1$. Critical phase I is found at $\lambda<\lambda_c$ in the $N=3$ chain. Critical phase II occupies $\lambda_-<\lambda<\lambda_+$ and, for $N=4$, also appears at the corresponding negative couplings.}
    \label{fig:1}
\end{figure*}

We use several physical observables to characterize the phases and transitions of the periodic non-Hermitian $\mathbb{Z}_N$ chain for $N=3$ and $N=4$. Figure~\ref{fig:1} shows the $\mathbb{Z}_N$ ordered and disordered phases, together with the critical regions that emerge under PBC.
\subsection{Locating critical points from susceptibilities}
In Hermitian systems, a quantum phase transition is signaled by a nonanalyticity of the ground-state energy~\cite{Sachdev2011}. Its first derivative is discontinuous at a first-order transition, and a higher derivative may diverge at a continuous transition. A non-Hermitian system can undergo a transition that breaks $\mathcal{PT}$ symmetry, where two real levels coalesce at an exceptional point (EP) and then form a complex-conjugate pair~\cite{BenderBoettcher1998,AshidaGongUeda2020}. A transition can also occur when the real parts of two competing levels cross.

As discussed in Sec.~\ref{sec:model}, the unitary $V$ relates $\lambda$ and $-\lambda$ for even $N$. For odd $N$, the ground states at positive and negative $\lambda$ must be studied separately because neither $V$ nor KW duality relates them. This asymmetry is already visible in the exact spectrum of the open chain~\cite{Baxter1989PLA,Fendley2014}. For positive $\lambda$, the gap closes at $\lambda=1$, while on the negative axis two quasienergies coalesce at an EP~\cite{HenryBatchelor2023}. For finite even $L$, this EP lies on the real axis at $\lambda_{\rm EP}(L)$ and approaches $\lambda=-1$ as $L\to\infty$.

\begin{figure}
    \centering
    \includegraphics[width=1\linewidth]{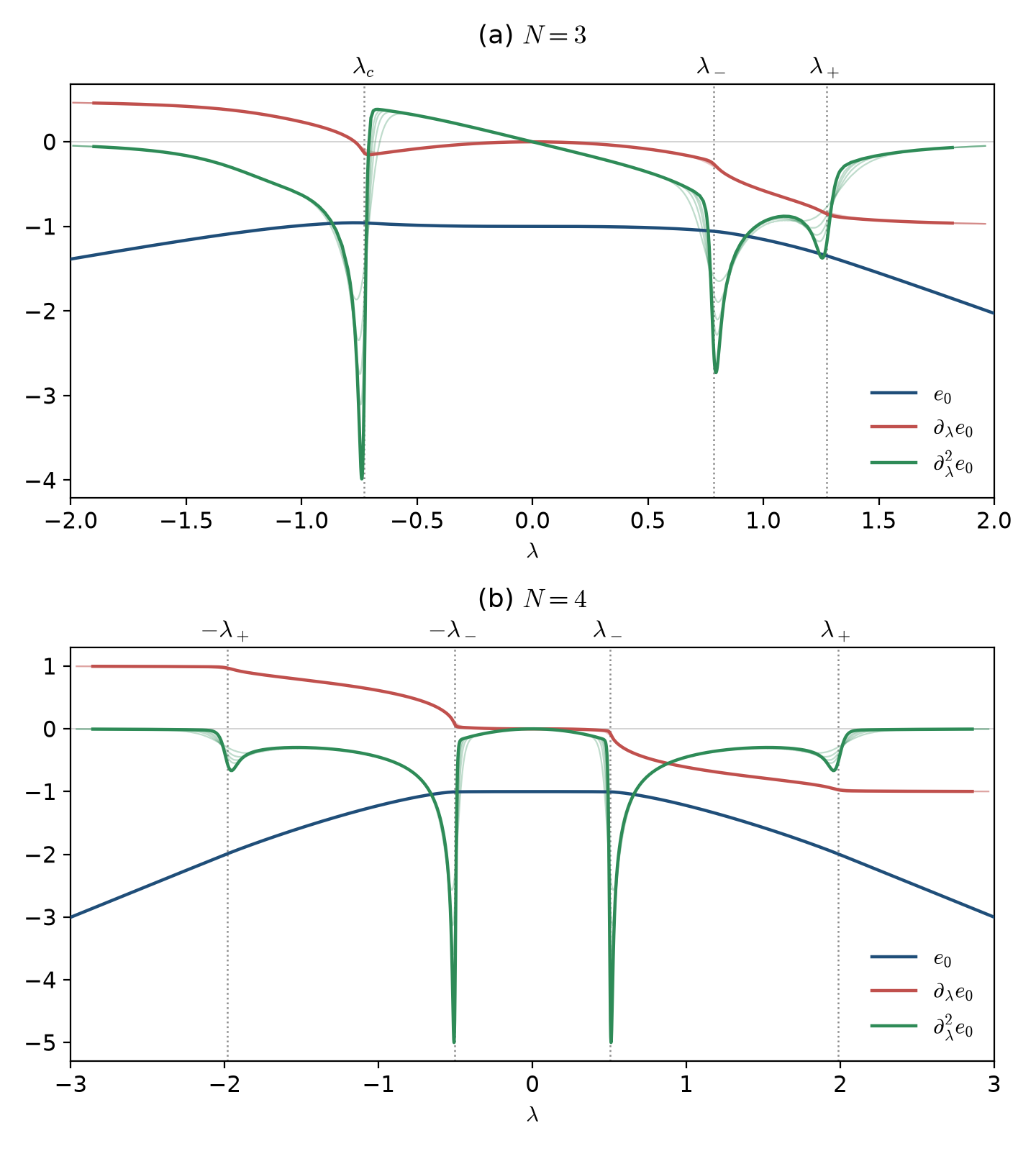}
    \caption{Ground-state energy per site $e_0$ and its first two derivatives with respect to $\lambda$ for (a) $N=3$ and (b) $N=4$. Thick lines show $L=96$, and thin lines show $L=24$, $36$, $48$, and $60$. The dotted vertical lines mark $\lambda_c$, $\lambda_-$, and $\lambda_+$ for $N=3$ and $\pm\lambda_-$ and $\pm\lambda_+$ for $N=4$.}
    \label{fig:2}
\end{figure}

Figure~\ref{fig:2} shows the ground-state energy per site $e_0=E_0/L$ of the periodic chain and its first two derivatives with respect to $\lambda$ for even $L$. Over $-2\le\lambda\le2$, $e_0$ and $\partial e_0/\partial\lambda$ vary smoothly, whereas the peaks in the energy susceptibility $\chi_e=-\partial^2e_0/\partial\lambda^2$ sharpen with increasing $L$. The sharpening peaks and the smooth first derivative are consistent with continuous transitions. For $N=3$, the peaks drift toward $\lambda_c\approx-0.731$, $\lambda_-\approx0.785$, and $\lambda_+\approx1.275$, in agreement with the exact spectral equations of the periodic chain~\cite{LiLiuBatchelor2026}. Self-duality pairs the two positive transitions through $\lambda_+\lambda_-=1$ and places them in the same universality class. For $N=4$, the peaks approach $\lambda=\pm\lambda_-$ and $\lambda=\pm\lambda_+$, with $\lambda_-\approx0.504$ and $\lambda_+\approx1.984$.

The self-dual point $\lambda=1$ is the sole transition of the Hermitian clock chain and the open free parafermion chain at positive coupling for $N=3$ and $4$~\cite{OrtizCobaneraNussinov2012,AlcarazBatchelorLiu2017}. In the periodic non-Hermitian chain, $\chi_e$ shows neither a peak nor growth with $L$ at $\lambda=1$. The self-dual point instead lies inside an intermediate critical phase. The $(1+1)$-dimensional low-energy description of the Hermitian $\mathbb{Z}_N$ chain yields such a phase only for $N\geq5$~\cite{Elitzur1979,OrtizCobaneraNussinov2012,SunVekuaCobaneraOrtiz2019}.

\begin{figure*}
    \centering
    \includegraphics[width=1\linewidth]{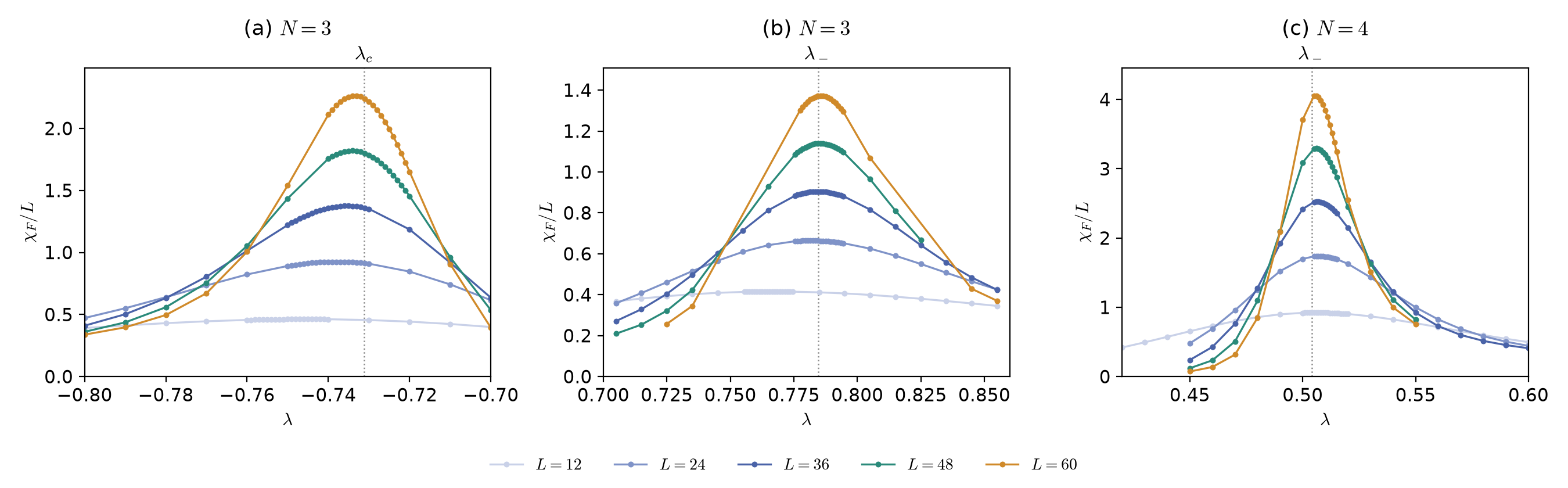}
    \caption{Biorthogonal fidelity susceptibility per site $\chi_F/L$ for $L=12$, $24$, $36$, $48$, and $60$. The panels show the regions near (a) $\lambda_c$ for $N=3$, (b) $\lambda_-$ for $N=3$, and (c) $\lambda_-$ for $N=4$. The dotted vertical lines mark the transition points.}
    \label{fig:3}
\end{figure*}

Like the energy susceptibility $\chi_e$, the fidelity susceptibility $\chi_F$ probes ground-state fluctuations near a quantum critical point~\cite{YouLiGu2007,CamposVenuti2007,Gu2010}. The fidelity susceptibility is the more sensitive of the two, and $\chi_e$ corresponds to the generalized fidelity susceptibility with $k=1/2$~\cite{PhysRevA.77.032111}. With biorthogonal normalization and completeness, the fidelity between ground states at $\lambda$ and $\lambda+\delta\lambda$ is~\cite{Tzeng2021,Tu2023,SunTangKou2022}
\begin{equation}
    F(\lambda, \delta\lambda) = \langle \psi_0^L(\lambda) | \psi_0^R(\lambda + \delta\lambda) \rangle \langle \psi_0^L(\lambda + \delta\lambda) | \psi_0^R(\lambda) \rangle.
\end{equation}
The corresponding biorthogonal fidelity susceptibility is defined by
\begin{equation}\label{eq17}
    \chi_F= \lim_{\delta \lambda \to 0} \frac{- \ln F}{\delta \lambda ^2 }.
\end{equation}
Figure~\ref{fig:3} shows the fidelity susceptibility per site $\chi_F/L$ near the three transitions adjacent to the ordered phase. These transitions occur at $\lambda_c$ and $\lambda_-$ for $N=3$ and at $\lambda_-$ for $N=4$. In each case, $\chi_F/L$ develops a single peak that grows and sharpens with increasing $L$. Its position gives a finite-size estimate that converges to the critical coupling in the thermodynamic limit. The peaks are positive, whereas the real part of the biorthogonal fidelity susceptibility tends to $-\infty$ near an EP~\cite{Tzeng2021,Tu2023}. This difference identifies the observed peaks with critical points distinct from EPs.
The duality transformation in Sec.~\ref{sec:model} is independent of $\lambda$ and therefore preserves the fidelity between ground states. The fidelity at $\lambda$ and $\lambda+\delta\lambda$ equals that at $1/\lambda$ and $1/(\lambda+\delta\lambda)$, which gives
\begin{equation}
    \chi_F(\lambda)=\lambda^{-4}\,\chi_F(1/\lambda)\qquad(\lambda>0).
    \label{eq:chiFdual}
\end{equation}
In the thermodynamic limit, the peak at $\lambda_-$ thus has a counterpart at $\lambda_+=1/\lambda_-$. For $N=4$, the unitary $V$ gives $\chi_F(-\lambda)=\chi_F(\lambda)$ and accounts for the corresponding transitions at $-\lambda_\mp$.

\subsection{Character of the phases}
We next use excitation gaps and order parameters to characterize the phases.

\subsubsection{Energy gaps}
\begin{figure*}
    \centering
    \includegraphics[width=1\linewidth]{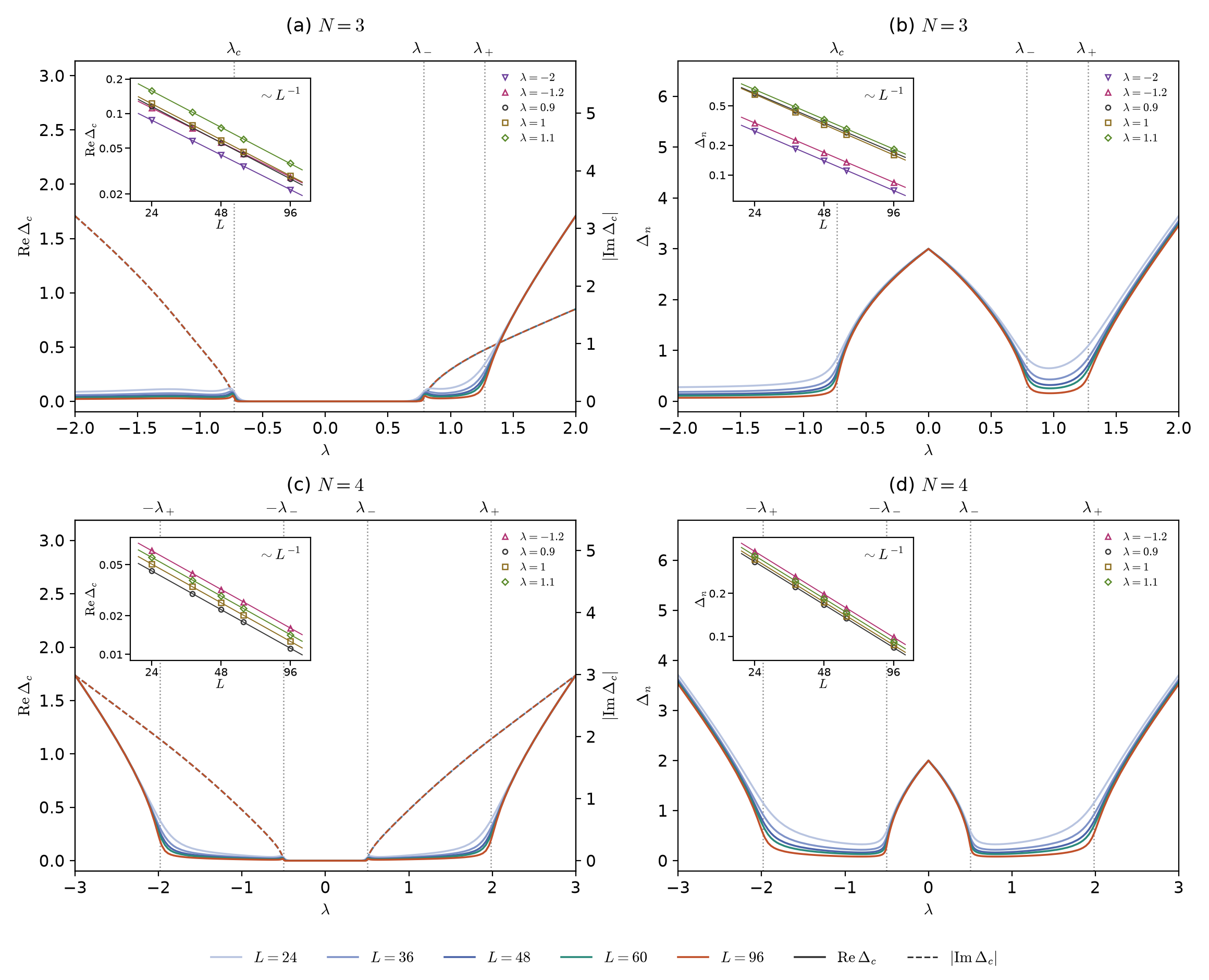}
    \caption{Charge and neutral gaps as functions of $\lambda$ for $L=24$, $36$, $48$, $60$, and $96$. Panels (a) for $N=3$ and (c) for $N=4$ show the real part ${\rm Re}\,\Delta_c$ (solid lines, left axis) and the magnitude $|{\rm Im}\,\Delta_c|$ (dashed lines, right axis) in the sector $q=1$. Panels (b) for $N=3$ and (d) for $N=4$ show the neutral gap $\Delta_n$. The dotted vertical lines mark the transition points. The insets show the gaps against $L$ on logarithmic axes. The couplings are $\lambda=-2$ and $-1.2$ in critical phase I for $N=3$ and $\lambda=0.9$, $1$, and $1.1$ in critical phase II for both $N$. For $N=4$, critical phase II is also shown at the negative coupling $\lambda=-1.2$. The lines in the insets are power-law fits that are all close to $L^{-1}$.}
    \label{fig:4}
\end{figure*}

We write $E_q^{(n)}$ for the $n$th energy level in charge sector $q$, indexed from $n=0$ denotes the lowest state in the corresponding sector. The neutral gap $\Delta_{\rm n}=E_{0}^{(1)}-E_0$ lies within the neutral sector, while the charge gap $\Delta_{\rm c}(q)=E_{q}^{(0)}-E_0$ connects the ground state to a sector with $q\neq0$. Figure~\ref{fig:4} shows both gaps as functions of $\lambda$ for several chain lengths. The relation $\mathcal{C}H\mathcal{C}^{-1}=H^{\dagger}$ ensures that sectors $q$ and $N-q$ have complex-conjugate charge gaps. We therefore show ${\rm Re}\,\Delta_c$ and $|{\rm Im}\,\Delta_c|$ for $q=1$ in the main panels. We calculate the gaps for $L=24$, $36$, $48$, $60$, and $96$. For $\lambda>1$, we obtain the neutral gap from $\Delta_n(\lambda)=\lambda\,\Delta_n(1/\lambda)$.

Table~\ref{tab:gaps} summarizes how the gaps distinguish the $\mathbb{Z}_N$ ordered phase, the disordered phase, and the critical phases. Critical phase I occurs for odd $N$ at $\lambda<\lambda_c$, and critical phase II occupies $\lambda_-<\lambda<\lambda_+$. For even $N$, the unitary $V$ maps critical phase II to $-\lambda_+<\lambda<-\lambda_-$, and critical phase I is absent.

The charge gap $\Delta_c$ vanishes exponentially with $L$ for $\lambda_c<\lambda<\lambda_-$ at $N=3$ and for $|\lambda|<\lambda_-$ at $N=4$. The exponential closing of the charge gap signals $\mathbb{Z}_N$ order and an $N$-fold ground-state degeneracy in the thermodynamic limit. This behavior connects to the ordered product ground states at $\lambda=0$, where the exact ground-state energy is $E_0=-L$. The neutral gap starts at $\Delta_n(N=3,\lambda=0)=3$ and $\Delta_n(N=4,\lambda=0)=2$ and remains finite throughout the ordered phase. On finite rings, both the real and imaginary parts of $\Delta_c$ leave the exponentially small regime as the chain passes through $\lambda_c$ and $\lambda_-$ for $N=3$, or through $\pm\lambda_-$ for $N=4$.

For positive $\lambda$, KW duality maps the ordered phase to the disordered phase at $\lambda>\lambda_+$ through the operators in Eq.~\eqref{eq:dualops}. This relation holds for any $N$ and applies to both $N=3$ and $N=4$. As $\lambda\to\infty$, the leading Hamiltonian $-\lambda\sum_j X_j$ describes decoupled clocks with a product ground state for either boundary condition. In the disordered phase, the charge gap is complex and independent of $L$, with a magnitude that increases as $\lambda$ grows. The neutral gap converges to a finite value with increasing $L$.

In critical phase II, $\Delta_n$ and ${\rm Re}\,\Delta_c$ both close as $1/L$, while $|{\rm Im}\,\Delta_c|$ remains finite and independent of $L$. The insets of Fig.~\ref{fig:4} show the gaps as functions of $L$ at $\lambda=0.9$, $1$, and $1.1$. Fits to powers of $L$ give decay exponents between $0.99$ and $1.05$ for $N=3$ and $1.00$ for $N=4$. Thus, the real part of the spectrum is gapless throughout critical phase II, and the magnitude of the imaginary part of the charge gap grows continuously from zero at $\lambda_-$. The region $-\lambda_+<\lambda<-\lambda_-$ for $N=4$ shows the same behavior by symmetry under $V$, as illustrated at $\lambda=-1.2$ in the insets.

For $N=3$, the sole transition on the negative axis occurs at $\lambda_c\approx-0.731$ and separates the $\mathbb{Z}_3$ ordered phase from critical phase I. For $\lambda<\lambda_c$, the neutral gap and the real part of the charge gap close as in critical phase II, and the imaginary part of the charge gap stays finite with increasing $L$. The fitted decay exponents in the insets of Fig.~\ref{fig:4}(a) and (b) are $1.00$ at both couplings. Critical phase I extends to $\lambda=-2$, the most negative coupling shown, with no indication of a disordered phase at negative $\lambda$ for $N=3$.

The energy and gap results place the self-dual point inside critical phase II for both $N=3$ and $N=4$. The intermediate phase thus occurs at smaller $N$ than in the Hermitian $\mathbb{Z}_N$ chain, whose low-energy effective theory yields a critical phase for $N\geq5$~\cite{Elitzur1979,OrtizCobaneraNussinov2012,SunVekuaCobaneraOrtiz2019}.

\begin{table*}
\caption{Dependence of the charge gap $\Delta_c$ in sector $q=1$ and the neutral gap $\Delta_n$ on $L$ across the phases.}
\label{tab:gaps}
\begin{ruledtabular}
\begin{tabular}{llllll}
Phase & Region for $N=3$ & Region for $N=4$ & ${\rm Re}\,\Delta_c$ & ${\rm Im}\,\Delta_c$ & $\Delta_n$ \\
\hline
Critical phase I & $\lambda<\lambda_c$ & Absent & $\propto 1/L$ & finite, independent of $L$ & $\propto 1/L$ \\
$\mathbb{Z}_N$ ordered & $\lambda_c<\lambda<\lambda_-$ & $|\lambda|<\lambda_-$ & exponentially small & exponentially small & finite \\
Critical phase II & $\lambda_-<\lambda<\lambda_+$ & $\lambda_-<|\lambda|<\lambda_+$ & $\propto 1/L$ & finite, independent of $L$ & $\propto 1/L$ \\
Disordered & $\lambda>\lambda_+$ & $|\lambda|>\lambda_+$ & finite & finite & finite \\
\end{tabular}
\end{ruledtabular}
\end{table*}

\subsubsection{Order parameter}
\label{sec:order}
The operator $Z_j$ carries one unit of $\mathbb{Z}_N$ charge, so $\langle Z_j\rangle$ vanishes in the neutral ground state of a finite ring. We therefore characterize $\mathbb{Z}_N$ order using the biorthogonal two-point function and the order parameter $m^2$,
\begin{equation}
  C_{LR}(r)=\frac{\langle L|Z_iZ_{i+r}^{\dagger}|R\rangle}{\langle L|R\rangle},\qquad m^2=\lim_{L\to\infty}C_{LR}(L/2),
  \label{eq:CLR}
\end{equation}
while KW duality gives the complementary string correlation
\begin{equation}
  D_{LR}(r)=\frac{\langle L|\prod_{k=i+1}^{i+r}X_k|R\rangle}{\langle L|R\rangle},
  \label{eq:DLR}
\end{equation}
which serves as a disorder parameter~\cite{FradkinSusskind1978,FradkinKadanoff1980}. Both correlations are real and satisfy the exact relation $C_{LR}(r;\lambda)=D_{LR}(r;1/\lambda)$ for positive $\lambda$ at any finite $L$.

\begin{figure}
    \centering
    \includegraphics[width=1\linewidth]{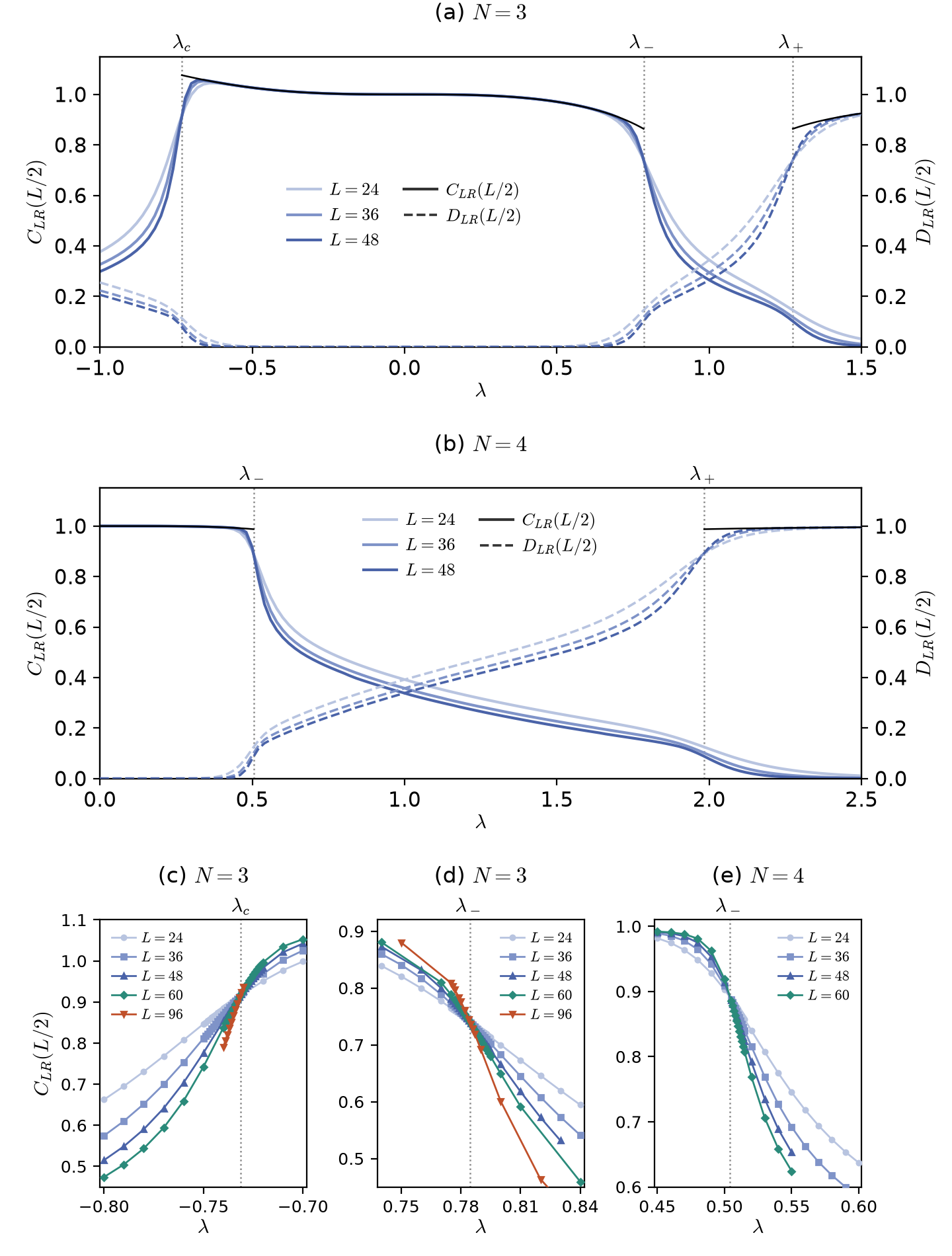}
    \caption{Order parameter $C_{LR}(L/2)$ (solid lines, left axis) and string correlation $D_{LR}(L/2)$ (dashed lines, right axis). Panels (a) for $N=3$ and (b) for $N=4$ show the correlations as functions of $\lambda$ for $L=24$, $36$, and $48$. The black lines show Eq.~\eqref{eq:m2} in the ordered phase and its dual $(1-\lambda^{-N})^{(N-1)/N^2}$ in the disordered phase. Panels (c) to (e) show crossings of $C_{LR}(L/2)$ for different sizes near $\lambda_c$ for $N=3$ and $\lambda_-$ for $N=3$ and $4$. The dotted vertical lines mark the transition points.}
    \label{fig:5}
\end{figure}

Figures~\ref{fig:5}(a) and \ref{fig:5}(b) show $C_{LR}(L/2)$ and $D_{LR}(L/2)$ as functions of $\lambda$. In the ordered phase, $C_{LR}(L/2)$ is independent of $L$ and agrees numerically with the chiral Potts order parameter evaluated at $k'^2=\lambda^N$~\cite{AlbertiniMcCoyPerkTang1989,Baxter2005},
\begin{equation}
  m^2=(1-\lambda^N)^{(N-1)/N^2}.
  \label{eq:m2}
\end{equation}
In the disordered phase, $C_{LR}(L/2)$ decays exponentially with $L$, while $D_{LR}(L/2)$ tends to the dual value $(1-\lambda^{-N})^{(N-1)/N^2}$. The order parameter provides an independent estimate of the critical couplings. As shown in panels (c) to (e) of Fig.~\ref{fig:5}, the curves for $C_{LR}(L/2)$ at different system sizes cross near the transitions adjacent to the ordered phase. At $\lambda_+$ the same crossing occurs for $D_{LR}(L/2)$. The couplings inferred from these crossings agree with the estimates from the energy and fidelity susceptibilities.

\begin{figure*}
    \centering
    \includegraphics[width=1\linewidth]{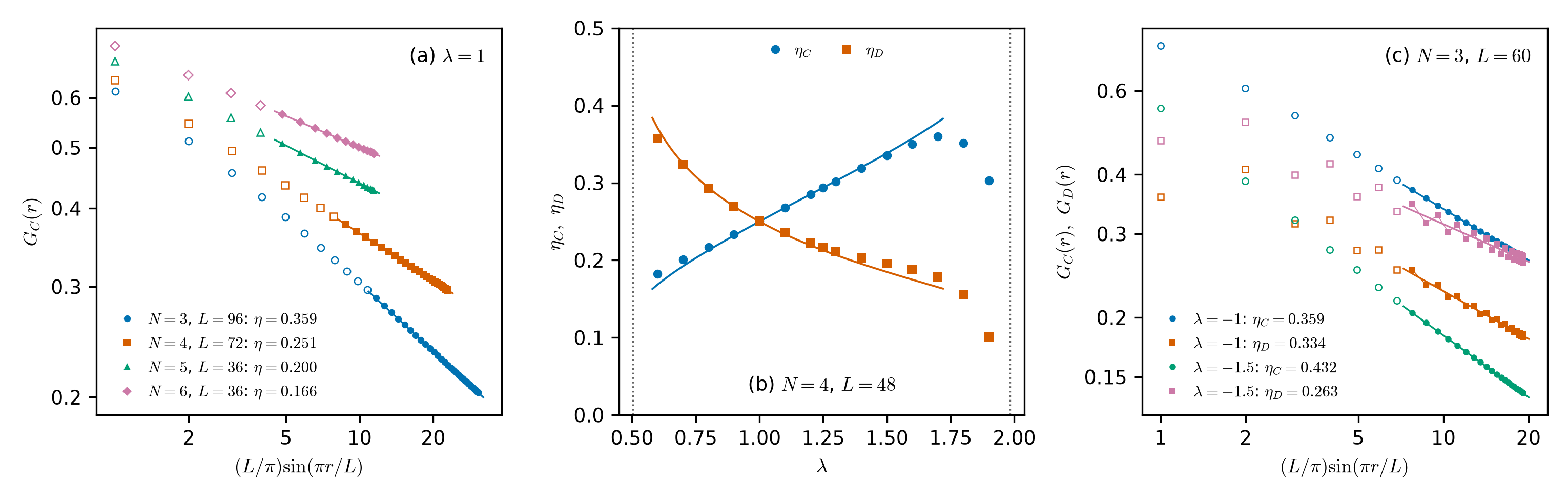}
    \caption{Decay of the order and string correlations in the critical phases. Panel (a) shows $G_C(r)$ against the chord distance $\rho=(L/\pi)\sin(\pi r/L)$ at $\lambda=1$. Panel (b) shows $\eta_C$ (circles) and $\eta_D$ (squares) for $N=4$ in critical phase II at $L=48$. The dotted vertical lines for $\lambda_-$ and $\lambda_+$ indicate the phase boundaries, and the solid lines show the results from the excitation spectrum. Panel (c) shows $G_C$ (circles) and $G_D$ (squares) in critical phase I for $N=3$ at $\lambda=-1$ and $-1.5$, with $L=60$. In panels (a) and (c), the straight lines fit Eq.~\eqref{eq:eta} over $L/8\le r\le L/2$ (filled symbols), and the legends give the fitted exponents. The thin lines for $G_D$ in panel (c) include the alternating correction.}
    \label{fig:6}
\end{figure*}

In the critical phases, both correlations decay algebraically on a ring of $L$ sites according to~\cite{Cardy1984}
\begin{equation}
  G_C(r)\propto\rho^{-\eta_C},\qquad G_D(r)\propto\rho^{-\eta_D},\qquad \rho=\frac{L}{\pi}\sin\frac{\pi r}{L},
  \label{eq:eta}
\end{equation}
where $\rho$ is the chord distance. Since the chain lacks reflection symmetry, $C_{LR}(r)\neq C_{LR}(L-r)$, and we use the geometric mean $G_C(r)=\sqrt{C_{LR}(r)\,C_{LR}(L-r)}$. We define $G_D$ in the same way from $D_{LR}$. At $r=L/2$, Eq.~\eqref{eq:eta} gives $C_{LR}(L/2)\propto L^{-\eta_C}$ and $D_{LR}(L/2)\propto L^{-\eta_D}$. Both order and disorder parameters vanish in the thermodynamic limit, but the power-law decay shows that the critical phases have quasi-long-range order. We obtain the exponents by fitting Eq.~\eqref{eq:eta} at fixed $L$ over $L/8\le r\le L/2$, as shown in Fig.~\ref{fig:6}.

At the self-dual point, $C_{LR}=D_{LR}$ and the two exponents coincide. Figure~\ref{fig:6}(a) shows $G_C$ at $\lambda=1$ for $N=3$, $4$, $5$, and $6$. The fits give $\eta=0.251$ for $N=4$ at $L=72$, and $0.200$ for $N=5$ and $0.166$ for $N=6$ at $L=36$. These results agree with the value $\eta=1/N$ required at the self-dual point of the $c=1$ conformal field theory discussed in Sec.~\ref{sec:critical}. For $N=3$, the fit gives $\eta=0.359$ at $L=96$, and the fitted value decreases with increasing $L$ for $L\ge60$. A linear extrapolation in $1/L$ yields values from $0.34$ to $0.35$, consistent with convergence to $1/3$ from above. Away from the self-dual point, the two exponents differ and vary continuously with $\lambda$. Figure~\ref{fig:6}(b) shows that $\eta_C$ increases and $\eta_D$ decreases across critical phase II for $N=4$, with the two curves crossing at $\lambda=1$. The duality exchanges the exponents according to $\eta_D(\lambda)=\eta_C(1/\lambda)$. Both correlations also decay algebraically in critical phase I, as shown for $N=3$ in Fig.~\ref{fig:6}(c). In this phase, $D_{LR}(r)$ alternates in sign as $(-1)^r$, and its magnitude has a correction that differs for even and odd $r$. We account for this correction by fitting $\ln G_D=a-\eta_D\ln\rho+b\,(-1)^r\rho^{-w}$. At $L=60$, the exponents are $\eta_C=0.359$ and $\eta_D=0.334$ at $\lambda=-1$, and $\eta_C=0.432$ and $\eta_D=0.263$ at $\lambda=-1.5$. Section~\ref{sec:critical} relates these exponents to the low-energy spectrum.

\subsubsection{Entanglement and effective central charge}

We use the biorthogonal entanglement entropy as a further diagnostic of the phases and their boundaries. Singular behavior in the entanglement entropy can locate quantum critical points described by conformal field theory (CFT)~\cite{Vidal2003}. For a conformally invariant state on a periodic chain, the entropy follows the Calabrese-Cardy formula with effective central charge $c$~\cite{Holzhey1994,CalabreseCardy2004},
\begin{equation}
    S(L, l) = S_0 + \frac{c}{3} \ln \left[ \frac{L}{\pi} \sin\left(\frac{\pi l}{L}\right) \right],
    \label{eq:CC}
\end{equation}
where $S_0$ is a nonuniversal constant. The lengths $L$ and $l$ refer to the full chain and subsystem $A$, respectively. A general CFT framework for non-Hermitian systems remains incomplete, but effective central charges are established in settings such as complex CFT and the Yang-Lee Ising CFT~\cite{Bianchini2015,Couvreur2017,TuTzengChang2022,Tang2024}. For a subsystem $A$ with complement $B$, we calculate the biorthogonal reduced density matrix~\cite{ChangYouWenRyu2020,TuTzengChang2022} as
\begin{equation}
    \rho_A = \operatorname{Tr}_B \left( |\psi_R\rangle \langle \psi_L| \right).
\end{equation}
This matrix gives the biorthogonal von Neumann entanglement entropy
\begin{equation}
    S_A = -\operatorname{Tr} \left( \rho_A \ln \rho_A \right).
\end{equation}
We denote the entropy of half the ring, with $l=L/2$, by $S_{LR}$. We compute it from the DMRG ground states and find that its imaginary part vanishes within numerical accuracy.

\begin{figure}
    \centering
    \includegraphics[width=1\linewidth]{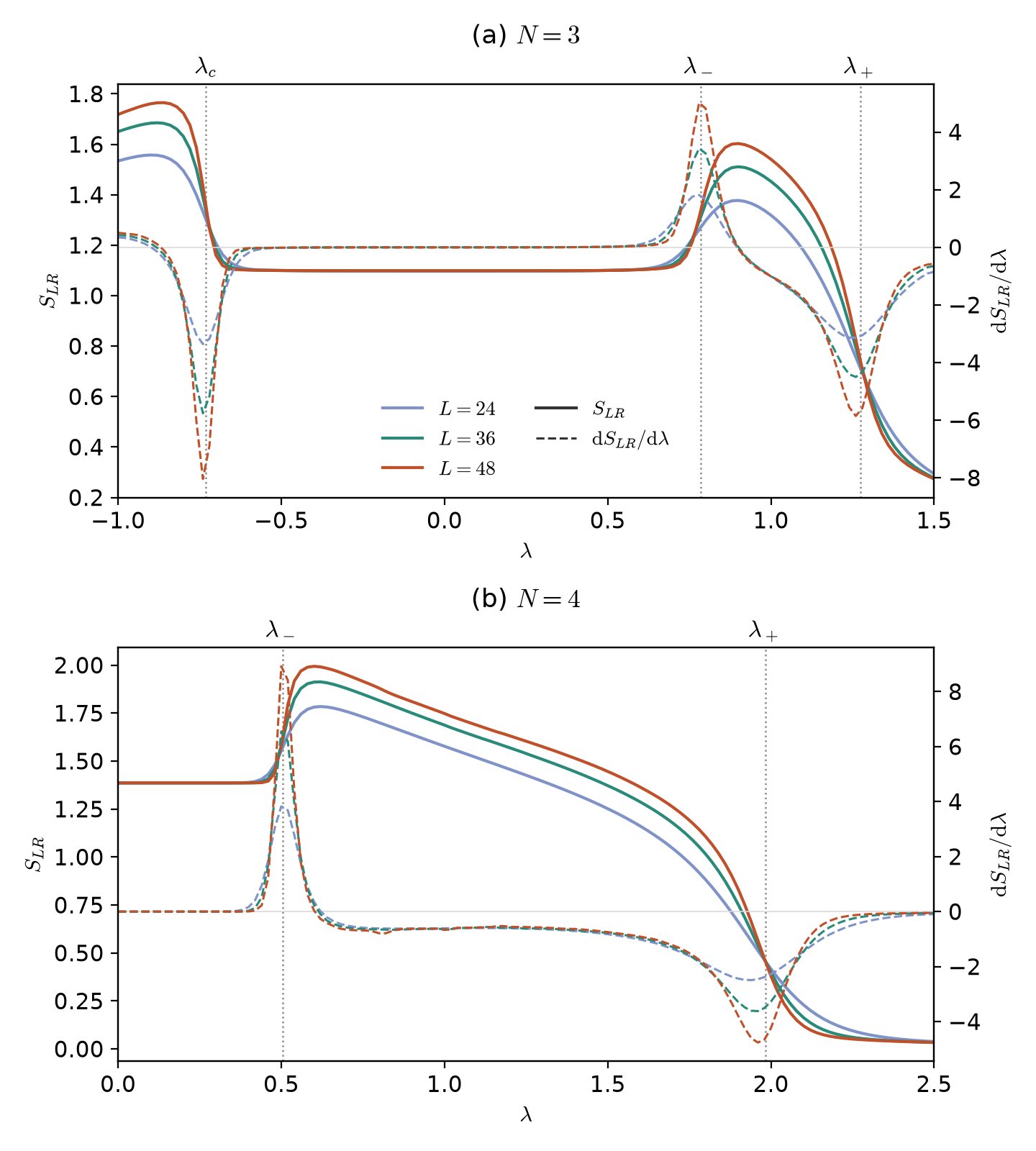}
    \caption{Biorthogonal entanglement entropy $S_{LR}$ for half the ring (solid lines, left axis) and its derivative $\partial S_{LR}/\partial\lambda$ (dashed lines, right axis) for (a) $N=3$ and (b) $N=4$. The dotted vertical lines mark the transition points.}
    \label{fig:7}
\end{figure}

Figure~\ref{fig:7} shows the biorthogonal entanglement entropy $S_{LR}$ as a function of $\lambda$. The entropy varies smoothly through the transitions, while its derivative $\partial S_{LR}/\partial\lambda$ develops a sharp extremum that grows in magnitude with $L$. These extrema locate the same transitions as $\chi_e$, $\chi_F$, and the order parameter. The variation of the entropy also distinguishes the different phases. In the $\mathbb{Z}_N$ ordered phase, $S_{LR}$ takes the value $\ln N$ independently of $L$, as expected for a superposition of the $N$ ordered states with total charge $q=0$. In the disordered phase, the entropy is small and independent of $L$, and it tends to zero as $\lambda$ increases toward the product state limit. In critical phases I and II, the entropy grows logarithmically with $L$.

\begin{figure*}
    \centering
    \includegraphics[width=1\linewidth]{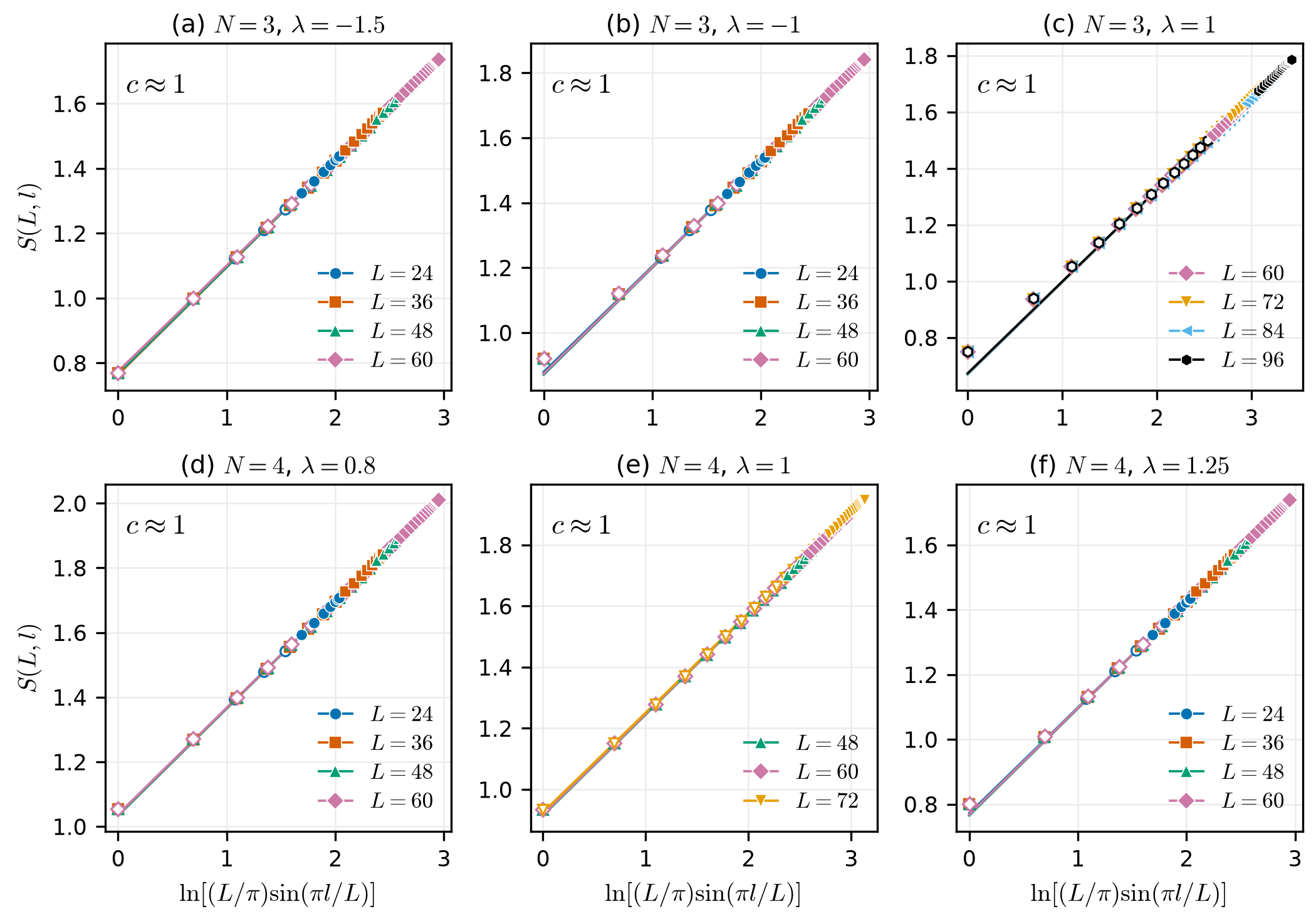}
    \caption{Entanglement entropy $S(L,l)$ of a block of $l\le L/2$ sites against $\ln[(L/\pi)\sin(\pi l/L)]$ in the critical phases. For $N=3$, panels (a) and (b) show critical phase I at $\lambda=-1.5$ and $-1$, and panel (c) shows critical phase II at $\lambda=1$. For $N=4$, panels (d), (e), and (f) show critical phase II at $\lambda=0.8$, $1$, and $1.25$. The lines fit Eq.~\eqref{eq:CC} at fixed $L$ over $L/4\le l\le3L/4$ and give $c\approx1$. The filled symbols indicate the points used for the fit, and the open symbols lie outside the fit window.}
    \label{fig:8}
\end{figure*}

Fitting the entropy to the Calabrese-Cardy form~\eqref{eq:CC} over $L/4\le l\le3L/4$ at fixed $L$ gives an effective central charge close to one in both critical phases (Fig.~\ref{fig:8}). At the self-dual point for $N=3$, the fits give $c=0.978$, $0.981$, $0.981$, and $0.977$ for $L=60$, $72$, $84$, and $96$. For $N=4$, they give $c=0.990$, $0.987$, and $0.978$ for $L=48$, $60$, and $72$.

In critical phase I for $N=3$, we use chain lengths from $24$ to $60$. The fitted values of $c$ range from $0.975$ to $0.988$ at $\lambda=-1$ and from $0.979$ to $0.993$ at $\lambda=-1.5$. In critical phase II for $N=4$, we use the same range of chain lengths. The fitted values of $c$ range from $0.989$ to $0.993$ at $\lambda=0.8$ and from $0.979$ to $0.991$ at $\lambda=1.25$. In the ordered and disordered phases, the entropy is independent of block length and the same fit gives $c=0$. The estimate $c\approx1$ suggests that both critical phases may admit a conformally invariant description with central charge $c=1$. The following section tests this possibility using the low-energy excitation spectrum.

\subsubsection{The two critical phases}
\label{sec:critical}
In both critical phases, the gaps in the real part of the spectrum close as $1/L$, and the imaginary energies of charged excitations are independent of $L$. The correlations decay algebraically, and the entanglement entropy gives $c\approx1$ in both phases. For negative $\lambda$ and odd $N$, frustration in the on-site term gives rise to critical phase I, which can be derived from the microscopic Hamiltonian. In the region where the Hermitian clock chain has an isolated critical point, critical phase II spans an extended interval. This phase belongs to a different universality class, and a microscopic derivation remains open.

We use three quantities from the finite-size spectrum to describe the critical phases~\cite{Cardy1984,Cardy1986}. The lowest levels of the $q=0$ sector at momenta $\pm2\pi/L$ are real and have excitation energies $2\pi v_\pm/L$. The velocities $v_+$ and $v_-$ correspond to propagation along and against the direction of charge transport by the bond term, respectively. We write the charge gap as
\begin{equation}
  \Delta_c=\frac{2\pi\bar v}{L}\,x_c+i\mu_I,\qquad \bar v=\frac{v_++v_-}{2},
  \label{eq:xc}
\end{equation}
where $x_c$ is the scaling dimension of the operator of unit charge and $\mu_I$ is the imaginary part of the gap. The mean $\bar\Delta_n$ of the two neutral gaps equals $2\pi\bar v/L$. Thus $x_c=\lim_{L\to\infty}{\rm Re}\,\Delta_c/\bar\Delta_n$ follows from the gaps alone and requires no assumption about $c$.

The same dimension governs the correlations of Sec.~\ref{sec:order}. In a compact boson theory with $c=1$~\cite{AlcarazBarberBatchelor1987,AlcarazBarberBatchelor1988}, $Z_j$ is the operator of unit charge and has dimension $x_c$. The string in Eq.~\eqref{eq:DLR} is the vortex operator of strength $1/N$ and has dimension $1/(4N^2x_c)$. These dimensions determine the exponents in Eq.~\eqref{eq:eta} through
\begin{equation}
  \eta_C=2x_c,\qquad \eta_D=\frac{1}{2N^2x_c}.
  \label{eq:etaxc}
\end{equation}

To derive critical phase I, we start with the on-site term $|\lambda|\sum_jX_j$ at $\lambda<0$. A site of charge $q$ has eigenvalue $\omega^{q}$ under $X_j$ and therefore carries on-site energy $|\lambda|\omega^{q}$. For odd $N$, the two charges $q_\pm=(N\pm1)/2$ that minimize the real part of the energy give
\begin{equation}
  |\lambda|\,\omega^{q_\pm}=-|\lambda|\Big[\cos\frac{\pi}{N}\pm i\sin\frac{\pi}{N}\Big].
  \label{eq:qpm}
\end{equation}
Each site therefore reduces to a two-level system, giving $2^L$ configurations that are degenerate in the real part of the energy. This degeneracy precludes a unique product state that could evolve into a gapped disordered phase at large $|\lambda|$. The bond operator $Z_jZ_{j+1}^{\dagger}$ lifts the degeneracy at first order by moving one unit of charge from site $j$ to site $j+1$. Within the degenerate manifold, it permits only the process $(q_+,q_-)\to(q_-,q_+)$ on neighboring sites. We identify a site with $q_j=q_+$ as occupied, with $n_j=1$. Applying a Jordan-Wigner transformation then gives the Hamiltonian for $\lambda\to-\infty$,
\begin{equation}
  H_{-\infty}=-|\lambda|L\cos\frac{\pi}{N}-i|\lambda|\sin\frac{\pi}{N}\sum_{j}(2n_j-1)-\sum_{j}c_{j+1}^{\dagger}c_j .
  \label{eq:Hneg}
\end{equation}
This is a totally asymmetric XX chain in which the fermions hop in one direction~\cite{GwaSpohn1992,Kim1995,HatanoNelson1996}. The conserved fermion number $N_f=\sum_jn_j$ couples to an imaginary chemical potential. On the ring, the hopping term gives the band $\varepsilon(k)=-e^{-ik}=-\cos k+i\sin k$, whose real part coincides with the dispersion of the Hermitian XX chain. A real ground state in the $q=0$ sector requires half filling and therefore even $L$. The ground state is then the Fermi sea $|k|<\pi/2$, with real velocities $v_+=v_-=1$ at the two Fermi points. The energy cost of adding one fermion is
\begin{equation}
  \Delta_c=-2i|\lambda|\sin\frac{\pi}{N}+\frac{2\pi}{L}\,\frac14+o(L^{-1}).
  \label{eq:DcXX}
\end{equation}
The limit $\lambda\to-\infty$ therefore gives a free-fermion conformal field theory with $c=1$, $x_c=1/4$, and an imaginary chemical potential of magnitude $|\mu_I|=2|\lambda|\sin(\pi/N)$. The microscopic conserved $U(1)$ charge counts fermions in the degenerate manifold. The imaginary chemical potential comes from the difference between the imaginary parts of the two on-site energies in Eq.~\eqref{eq:qpm}.

The derivation applies to every odd $N$, from the on-site energies in Eq.~\eqref{eq:qpm} to the charge gap in Eq.~\eqref{eq:DcXX}. Exact diagonalization confirms these results for $N=3$, $5$, and $7$, with deviations proportional to $1/|\lambda|$ as detailed in Appendix~\ref{app:XX}. For $N=3$, the gaps retain the form of Eq.~\eqref{eq:xc} throughout $\lambda<\lambda_c$. The dimension $x_c$ decreases continuously from $1/4$ as $|\lambda|$ falls, taking the values $0.223$, $0.210$, $0.167$, and $0.134$ at $\lambda=-2$, $-1.5$, $-1$, and $-0.8$, respectively.

The correlations in Fig.~\ref{fig:6}(c) agree with these spectral estimates. Substitution into Eq.~\eqref{eq:etaxc} gives $\eta_C=\eta_D=0.333$ at $\lambda=-1$ and gives $\eta_C=0.420$ and $\eta_D=0.265$ at $\lambda=-1.5$. The fitted $\eta_D$ values of $0.334$ and $0.263$ agree with these predictions within $1\%$. At $L=60$, the fitted $\eta_C$ values of $0.359$ and $0.432$ exceed the predictions by $8\%$ and $3\%$, respectively. They decrease from $0.379$ and $0.468$ at $L=24$, and linear extrapolation in $1/L$ gives an estimate between $0.32$ and $0.33$ for the first and $0.41$ for the second. Critical phase I thus extends from the free-fermion limit at $\lambda\to-\infty$ to the transition at $\lambda_c$. Frustration in the on-site term precludes a disordered product state and allows this phase to persist.

For critical phase II, the microscopic symmetry is $\mathbb{Z}_N$, and the self-dual point $\lambda=1$ lies inside the phase. In the absence of a comparable limit, we use the Hermitian clock model as a reference. Its Hamiltonian includes both terms in each conjugate pair,
\begin{equation}
  H_{\rm herm}(\lambda) = -\sum_{j=1}^{L}\big( Z_j Z_{j+1}^{\dagger}+Z_j^{\dagger} Z_{j+1}\big) - \lambda \sum_{j=1}^{L}\big( X_j+X_j^{\dagger}\big).
  \label{eq:Hherm}
\end{equation}
Since $H+H^{\dagger}=H_{\rm herm}$, the decomposition $H=\tfrac12H_{\rm herm}+\tfrac12(H-H^{\dagger})$ identifies half of the clock Hamiltonian at the same $\lambda$ as the Hermitian part of $H(\lambda)$. The second term in the decomposition gives the anti-Hermitian part of $H(\lambda)$.

The Hermitian chain is self-dual under $\lambda\to1/\lambda$~\cite{Elitzur1979,OrtizCobaneraNussinov2012} and has a single transition at $\lambda=1$ for $N=3$ and $N=4$. This transition separates the $\mathbb{Z}_N$ ordered phase at $\lambda<1$ from the disordered phase at $\lambda>1$. For $N=3$, this is the three-state Potts critical point, with central charge $c=4/5$ and order-operator dimension $x_\sigma=2/15$~\cite{Wu1982,Dotsenko1984,vonGehlenRittenberg1986}. For $N=4$, the chain is equivalent to two decoupled Ising chains and realizes a point on the Ashkin-Teller (AT) critical line with $c=1$ and $x_\sigma=1/8$~\cite{KohmotoDenNijsKadanoff1981}. An extended critical phase with $c=1$ occurs only for $N\ge5$, with two BKT transitions at reciprocal couplings~\cite{OrtizCobaneraNussinov2012,SunVekuaCobaneraOrtiz2019}.

At $\lambda=1$ in the non-Hermitian chain, the gap ratio gives $x_c=1/(2N)$. The $1/L^2$ correction to the ground-state energy per site gives an estimate consistent with $c=1$ for $N=3$ and $N=4$, in agreement with the entanglement entropy~\cite{BloteCardyNightingale1986,Affleck1986}. Self-duality requires the two correlations to coincide at $\lambda=1$, which implies $\eta_C=\eta_D$. Equation~\eqref{eq:etaxc} then gives $x_c=1/(2N)$ and $\eta=1/N$, as found from the correlations for $N$ from $3$ to $6$ in Fig.~\ref{fig:6}(a).

For $N=3$, the central charge and scaling dimension both differ from their values at the Potts point. For $N=4$, both values match those of two decoupled Ising chains, although the low-lying spectra of $H(1)$ and its Hermitian part differ, as shown in Fig.~\ref{fig:10} and discussed in Appendix~\ref{app:tower}. The Hermitian spectra contain a real neutral level at zero momentum corresponding to the energy operator, with dimension $4/5$ for $N=3$ and $1$ for $N=4$. This level has no counterpart in the non-Hermitian chain, whose lowest neutral excitations are two real levels with different velocities at momenta $\pm2\pi/L$. For $N=4$, the lowest level of charge two has dimension $4x_c=1/2$ in the non-Hermitian chain and dimension $1/4$ in its Hermitian part.

The self-dual point lies within a phase in which $x_c$ varies continuously and obeys $x_c(\lambda)\,x_c(1/\lambda)=1/(4N^2)$. For $N=4$, for example, $x_c=0.106$, $0.125$, and $0.147$ at $\lambda=0.8$, $1$, and $1.25$, respectively. The lines in Fig.~\ref{fig:6}(b) use the spectral values of $x_c(\lambda)$ in Eq.~\eqref{eq:etaxc} and agree with the exponents obtained from the correlations. For $N=4$ at $L=48$, the correlations give $\eta_C=0.2169$ and $0.2934$ at $\lambda=0.8$ and $1.25$, respectively. The spectral predictions are $2x_c=0.2128$ and $0.2937$, while the fitted values $\eta_D=0.2933$ and $0.2168$ reproduce those of $\eta_C$ with the couplings interchanged, as duality requires. The exponents agree with the two lines for $0.6\le\lambda\le1.6$ and depart from them only near the transitions.

The spectra for $N=3$ and $N=4$ thus differ from those of the Potts and AT classes, respectively. In both cases, the lowest levels follow a compact boson theory with $c=1$ and exponents that change continuously with $\lambda$. These features are shared by the critical phase that the Hermitian chain develops only for $N\ge5$.

We describe the low-energy spectra in both critical phases using the effective Hamiltonian
\begin{equation}
    H_{\rm IR}=e_\infty L+\bar v\,H_{\rm CFT}+u\,P+i\mu_I\,\hat n+i\tilde\mu_I\,\hat w ,
    \label{eq:HIR}
\end{equation}
where $e_\infty$ is the ground-state energy per site in the thermodynamic limit, and $H_{\rm CFT}$ and $P$ are the Hamiltonian and momentum of the $c=1$ compact boson on a ring of length $L$. The velocity parameter is $u=(v_+-v_-)/2$, and $\hat n$ and $\hat w$ are the $U(1)$ charge and the winding number. The last three terms commute with $H_{\rm CFT}$ and shift the eigenvalues without changing the eigenstates or the central charge.

For critical phase I, Eq.~\eqref{eq:HIR} follows from Eq.~\eqref{eq:Hneg} at $\lambda\to-\infty$, with $u=0$ and $|\tilde\mu_I|=2$. The imaginary part of the band equals $\pm i$ at the two Fermi points, so transferring a fermion from one to the other changes $w$ by one and costs $\pm2i$. For critical phase II, the $U(1)$ symmetry is emergent, and we test the effective Hamiltonian level by level against exact diagonalization for $L\le12$ at $N=3$ and $L\le10$ at $N=4$. It accounts for the $1/L$ correction to the ground-state energy with $c=1$ and the two real neutral levels. The lowest excitation of each charge $n$ has energy $(2\pi\bar v/L)\,n^2x_c+in\mu_I$ above the ground state. For $N=4$, the effective Hamiltonian also accounts for the first descendants of the charged levels.

The lowest states with winding number $w=\pm1$ in the $q=0$ sector form complex-conjugate pairs, which Eq.~\eqref{eq:HIR} places at $(2\pi\bar v/L)/(4x_c)\pm i\tilde\mu_I$ above the ground state. For $\lambda>0$, duality maps the ground state onto the ground state and the level of charge $\pm N$ at $1/\lambda$ onto the level of winding number $\pm1$ at $\lambda$, which gives $\tilde\mu_I(\lambda)=N\lambda\,\mu_I(1/\lambda)$ in critical phase II. This relation does not extend to critical phase I, where duality pairs the ground state with the level of largest real part. For $N=3$, only the lowest level of each sector has reached its asymptotic position at the available sizes. The higher levels remain size dependent, so the operator content beyond the lowest levels is still to be confirmed, as discussed in Appendix~\ref{app:tower}.

Power counting gives dimensions $N^2x_c$ and $1/(4x_c)$ for the $\mathbb{Z}_N$ anisotropy and the vortex operator, respectively. For $N=3$, the first dimension ranges from $1.2$ to $1.75$ and the second from $1.4$ to $1.95$ across critical phase II, so both perturbations are relevant. In a Hermitian chain, these perturbations would open a gap~\cite{Jose1977,Elitzur1979}. Our numerical results instead show that critical phase II remains gapless, which we hypothesize is due to the imaginary terms in the effective Hamiltonian. The anisotropy changes the charge by $\pm N$, and the vortex operator changes the winding number by $\pm1$. They therefore couple states whose imaginary energies differ by $N\mu_I$ and $\tilde\mu_I$, respectively. This hypothesis is consistent with the data and awaits a derivation.

\subsection{Critical exponents and universality}
\label{sec:exponents}
The critical phases have $c\approx1$ and gaps that close as $1/L$. In the Hermitian clock chain, a phase with these properties occurs for $N\ge5$ and is bounded by BKT transitions. At these transitions, the correlation length has an essential singularity and the susceptibilities remain finite~\cite{Berezinskii1971,KosterlitzThouless1973,Kosterlitz1974}. In the non-Hermitian chain, the peaks of $\chi_e$ and $\chi_F$ grow with $L$, and the order parameter remains finite on approach to the transition. We identify the type of transition by extracting the critical exponents from finite-size scaling at the transition points~\cite{FisherBarber1972}.

\begin{figure*}
    \centering
    \includegraphics[width=0.8\linewidth]{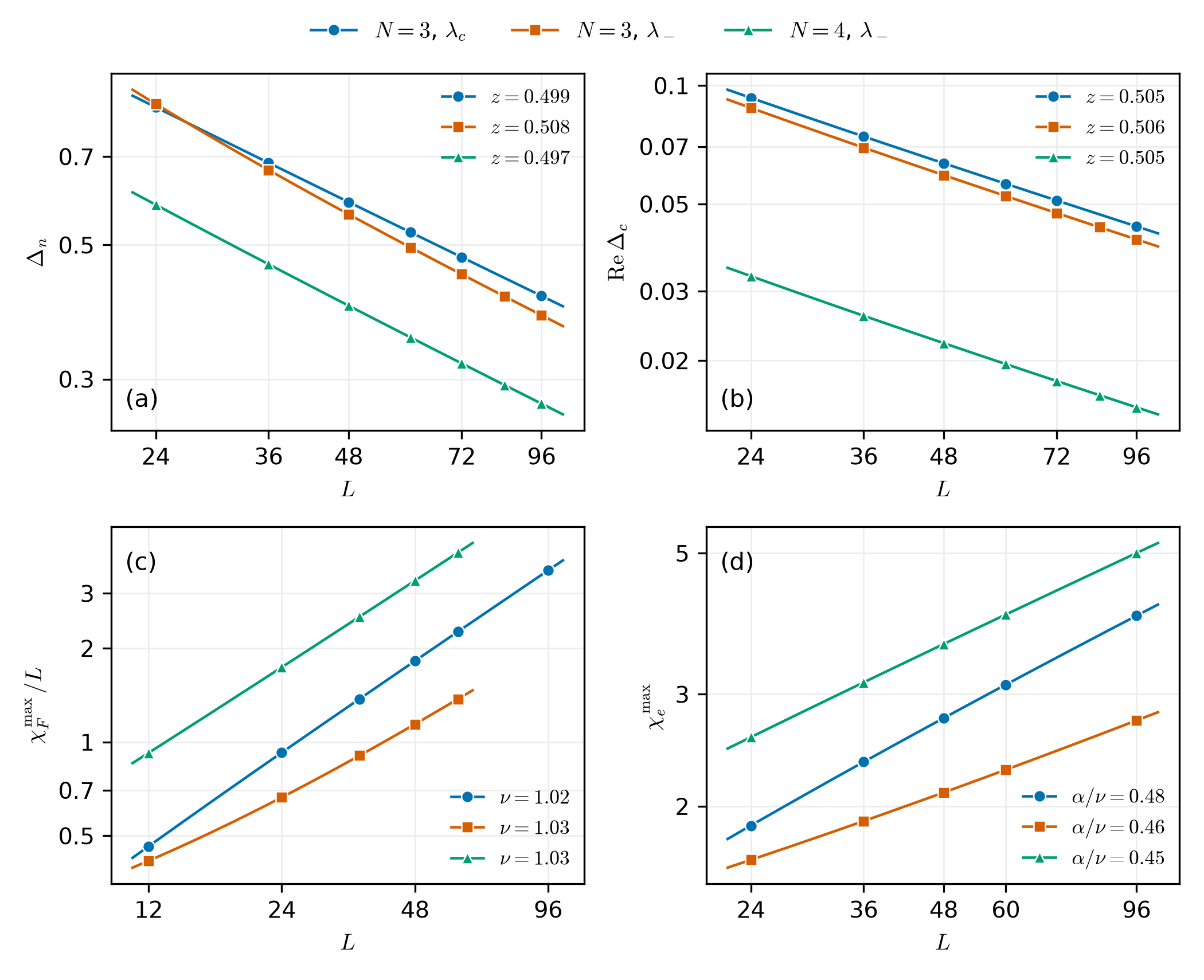}
    \caption{Finite-size scaling at the three transitions adjacent to the ordered phase, shown on logarithmic scales. Circles and squares denote $\lambda_c$ and $\lambda_-$ for $N=3$, respectively, and triangles denote $\lambda_-$ for $N=4$. Panels (a) and (b) show the neutral gap $\Delta_n$ and the real part of the charge gap ${\rm Re}\,\Delta_c$ at the transition points. Panels (c) and (d) show the peak heights of the fidelity susceptibility per site and the energy susceptibility, respectively. The lines include corrections to scaling using Eq.~\eqref{eq:corr} for the gaps and a power law plus a constant for the peak heights. The legends report the fitted exponents listed in Table~\ref{tab:exponents}.}
    \label{fig:9}
\end{figure*}

The dynamical exponent $z$ describes the power law with which the gaps close as the system size grows. The finite-size scaling of the fidelity susceptibility gives the correlation-length exponent $\nu$~\cite{CamposVenuti2007,Albuquerque2010}. The energy susceptibility is the analog of the specific heat and gives the exponent $\alpha$ of the ground-state energy singularity~\cite{Albuquerque2010}. The corresponding finite-size scaling relations are
\begin{equation}
  \Delta\sim L^{-z},\qquad \frac{\chi_F^{\max}}{L}\sim L^{2/\nu-1},\qquad \chi_e^{\max}\sim L^{\alpha/\nu}.
  \label{eq:fss}
\end{equation}
Figure~\ref{fig:9} shows the scaling at the three transitions adjacent to the ordered phase, namely $\lambda_c$ and $\lambda_-$ for $N=3$ and $\lambda_-$ for $N=4$. We use the neutral gap and the real part of the charge gap at the transition points, together with the peak heights of $\chi_F/L$ from Fig.~\ref{fig:3} and $\chi_e$ from Fig.~\ref{fig:2}. All four quantities follow nearly straight lines on logarithmic scales, with deviations from a pure power law that exceed the numerical uncertainty and produce a drift in the local exponents with $L$. Depending on the observable and the transition, fits to $AL^{\kappa}$ give $z$ between $0.52$ and $0.58$, $\nu$ between $1.01$ and $1.15$, and $\alpha/\nu$ between $0.36$ and $0.55$, as listed in Table~\ref{tab:exponents}.

At a conformally invariant critical point, the correction exponents follow from the scaling dimensions of irrelevant operators. The dimensions in Sec.~\ref{sec:critical} describe the critical phases, where $z=1$, whereas at the transition points $z\approx1/2$ and the levels do not form conformal towers. We therefore use empirical corrections of the same form for all three transitions and both values of $N$. For the gaps, which are available for six or seven sizes from $L=24$ to $96$, we use two correction terms,
\begin{equation}
  \Delta=AL^{-z}\left(1+bL^{-1/2}+cL^{-1}\right),
  \label{eq:corr}
\end{equation}
where $A$, $b$, and $c$ are fit parameters. For the peak heights, which are available for five or six sizes, we add an $L$-independent background to the power law and fit $AL^{\kappa}+B$. Here $\kappa=2/\nu-1$ for $\chi_F^{\max}/L$, and $\kappa=\alpha/\nu$ for $\chi_e^{\max}$.

We fix the correction exponents in Eq.~\eqref{eq:corr} at $1/2$ and $1$. A single correction term with a free exponent fits the gaps almost as well. The leading exponent is much less sensitive to this choice, with $z$ between $0.494$ and $0.515$ across the three fit forms.

The fits with corrections are plotted in Fig.~\ref{fig:9}. As listed in Table~\ref{tab:exponents}, the two gaps give $z$ between $0.497$ and $0.508$, while $\nu$ lies between $1.02$ and $1.03$ and $\alpha/\nu$ lies between $0.45$ and $0.48$. The peak heights give less precise estimates because they are available for fewer sizes and use a single correction term. Substituting a correction term proportional to $L^{-1/2}$ or $L^{-1}$ for the background gives $\nu$ between $1.00$ and $1.04$ and $\alpha/\nu$ between $0.40$ and $0.51$.

\begin{table*}
\caption{Critical exponents at the three transitions adjacent to the ordered phase, extracted from the scaling relations in Eq.~\eqref{eq:fss}. Uncorrected fits use $AL^{\kappa}$, while the corrected fits shown in Fig.~\ref{fig:9} use Eq.~\eqref{eq:corr} for the gaps and $AL^{\kappa}+B$ for the peak heights. The gap fits use sizes from $L=24$ to $96$ in steps of $12$, omitting $L=84$ at $\lambda_c$. The fits for $\chi_F^{\max}/L$ use sizes from $L=12$ to $60$ in steps of $12$, with an additional size of $L=96$ at $\lambda_c$. The fits for $\chi_e^{\max}$ use $L=24$, $36$, $48$, $60$, and $96$.}
\label{tab:exponents}
\begin{ruledtabular}
\begin{tabular}{llcccccc}
 & & \multicolumn{2}{c}{$N=3$, $\lambda_c$} & \multicolumn{2}{c}{$N=3$, $\lambda_-$} & \multicolumn{2}{c}{$N=4$, $\lambda_-$} \\
Quantity & Exponent & without & with & without & with & without & with \\
\hline
$\Delta_n$ & $z$ & $0.518$ & $0.499$ & $0.579$ & $0.508$ & $0.546$ & $0.497$ \\
${\rm Re}\,\Delta_c$ & $z$ & $0.543$ & $0.505$ & $0.555$ & $0.506$ & $0.553$ & $0.505$ \\
$\chi_F^{\max}/L$ & $\nu$ & $1.01$ & $1.02$ & $1.15$ & $1.03$ & $1.04$ & $1.03$ \\
$\chi_e^{\max}$ & $\alpha/\nu$ & $0.55$ & $0.48$ & $0.36$ & $0.46$ & $0.48$ & $0.45$ \\
\end{tabular}
\end{ruledtabular}
\end{table*}

The spectrum, the ground-state wave function, and the ground-state energy give independent estimates of $z$, $\nu$, and $\alpha$, respectively. In one spatial dimension, the hyperscaling relation connects these exponents through
\begin{equation}
  2-\alpha=\nu\,(1+z).
  \label{eq:hyper}
\end{equation}
The fitted values of $z$ and $\alpha/\nu$ yield $\nu$ between $1.01$ and $1.03$, in agreement with the estimates from the fidelity susceptibility. The results at the three transitions are consistent with
\begin{equation}
  z=\frac12,\qquad \nu=1,\qquad \alpha=\frac12 ,
  \label{eq:exponents}
\end{equation}
which satisfy Eq.~\eqref{eq:hyper} exactly. The fitted values deviate from these fractions by less than $2\%$ for $z$, by $2\%$ to $3\%$ for $\nu$, and by $5\%$ to $10\%$ for $\alpha/\nu$. The ratio $\alpha/\nu$ has the largest deviation of the three.

The remaining transitions share the same critical behavior by duality, which relates the ground-state energy and neutral gap at $\lambda_+$ to those at $\lambda_-$ through $e_0(\lambda)=\lambda\,e_0(1/\lambda)$ and $\Delta_n(\lambda)=\lambda\,\Delta_n(1/\lambda)$. Equation~\eqref{eq:chiFdual} gives the corresponding relation for the fidelity susceptibility. The charge gap provides a separate estimate because the duality relations leave it undetermined. Fits to ${\rm Re}\,\Delta_c$ at $\lambda_+$ give $z=0.49$ for both $N=3$ and $N=4$, with or without a correction term. For $N=4$, the unitary transformation $V$ relates these transitions to those at $-\lambda_\mp$.

In the Hermitian chain with $N=3$, the transition belongs to the three-state Potts class with $\nu=5/6$ and $\alpha=1/3$~\cite{Wu1982}. For $N=4$, the Hermitian chain is equivalent to two decoupled Ising chains and realizes a point on the AT line with $\nu=1$ and a logarithmic singularity corresponding to $\alpha=0$~\cite{KohmotoDenNijsKadanoff1981}. Both Hermitian transitions are Lorentz invariant and have a dynamical exponent of $z=1$. The non-Hermitian transitions instead have the same exponents at $N=3$ and $N=4$, with $z=1/2$ indicating that the gaps close as the square root of the inverse length.

A BKT transition would have gaps that close as $1/L$, as in the interior of the critical phase, and an infinite $\nu$. The peak of $\chi_e$ would also saturate as $L$ increases, whereas the data show power-law growth. The critical phases of the non-Hermitian chain are therefore bounded by continuous transitions with power-law singularities. Our calculations for $N=5$ and $N=6$ at small sizes also show no signatures of a BKT transition.

To consider large $N$, we write $Z_j=e^{i\theta_j}$ and $X_j=e^{2\pi i\hat q_j/N}$, where the integer charge $\hat q_j$ is conjugate to $\theta_j$. Expanding the on-site term for $\lambda>0$ then gives
\begin{equation}
  H\simeq-\lambda L+\frac U2\sum_j\hat q_j^{\,2}-\sum_j\cos(\theta_{j+1}-\theta_j)+i\sum_j\sin(\theta_{j+1}-\theta_j),
  \label{eq:rotor}
\end{equation}
with $U=4\pi^2\lambda/N^2$, up to a term linear in the total charge. The first three terms form the Hermitian $U(1)$ rotor chain, whose transition is of BKT type~\cite{KosterlitzThouless1973,Sachdev2011}. The last term is the anti-Hermitian part of the bond interaction and remains of order one as $N$ increases, so a reduction to the Hermitian $U(1)$ rotor theory is not automatic.

The exponents in Eq.~\eqref{eq:exponents} agree with those of a commensurate--incommensurate (C--IC) transition of Pokrovsky and Talapov after exchanging space and imaginary time~\cite{PokrovskyTalapov1979,Schulz1980}. In the usual quantum form of the C--IC transition, the exponents are $z'=2$ and $\nu'=1/2$. Exchanging space and imaginary time gives
\begin{equation}
  \nu=\nu'z'=1,\qquad z=\frac1{z'}=\frac12 ,
  \label{eq:rotated}
\end{equation}
as found at a phase boundary of the asymmetric XXZ chain, where the gaps also close as $L^{-1/2}$~\cite{AlbertiniDahmenWehefritz1996,Kim1997}.

The behavior of the order parameter also supports the mechanism of a C--IC transition, in which domain walls enter the commensurate ordered phase~\cite{Bak1982,HuseFisher1982,HaldaneBakBohr1983}. The order parameter remains finite on approach to the transition and vanishes beyond it, with the energy remaining continuous across the transition. On the incommensurate side, the domain walls have finite density and the correlations exhibit quasi-long-range order.

In the ordered phase, $m^2$ follows Eq.~\eqref{eq:m2} and remains finite up to the transition points. Its limiting values are $1.08$ at $\lambda_c$ and $0.86$ at $\lambda_-$ for $N=3$, and $0.99$ at $\lambda_-$ for $N=4$. At the crossing points discussed in Sec.~\ref{sec:order}, $C_{LR}(L/2)$ is independent of $L$, while in the critical phases it decays algebraically as in Eq.~\eqref{eq:eta}. The order parameter thus drops to zero at the transition without the power-law decrease on approach that characterizes a conventional continuous transition. Duality implies the corresponding drop in the disorder parameter at $\lambda_+$.

We identify the transition from the exponents and the behavior of the order parameter, with a microscopic derivation still open. A low-energy field theory that includes the anti-Hermitian part of the clock Hamiltonian could explain the critical phases, the transitions, and their dependence on $N$. Our results support the interpretation that boundary interactions may account for the different scaling behavior reported in Refs.~\cite{AlcarazBatchelor2018,FengChen2026}. Those studies focus on the self-dual point $\lambda=1$, which lies inside the non-Hermitian critical phase for periodic chains.

\section{Conclusion}
We studied the phase diagram of the non-Hermitian $\mathbb{Z}_N$ clock chain with periodic boundary conditions for $N=3$ and $N=4$.
The ground-state energy and its derivatives, the fidelity susceptibility, the order parameter, and the entanglement entropy identify the same transitions, in agreement with the exact spectral equations.
Critical phase II contains the self-dual point and separates the $\mathbb{Z}_N$ ordered phase from the disordered phase.
For odd $N$, critical phase I occupies the negative axis on the other side of the ordered phase, at $\lambda<\lambda_c$.
In both critical phases the gaps in the real part of the spectrum close as $1/L$, and the imaginary energies of the charged excitations are independent of $L$.
The correlations decay algebraically with exponents that vary continuously with $\lambda$, and the entanglement entropy yields an effective central charge $c\approx1$.

The phase diagram depends on the boundary conditions, a bulk effect characteristic of this non-Hermitian chain~\cite{AlcarazBatchelor2018,FengChen2026}.
For positive $\lambda$, the open chain is critical only at $\lambda=1$, where its free-parafermion spectrum gives the exponents $\nu_\parallel=1$, $\nu_\perp=2/N$, and $\alpha=1-2/N$~\cite{AlcarazBatchelorLiu2017}.
For the periodic chain the transitions at $\lambda_\pm$ and, for odd $N$, at $\lambda_c$ have exponents consistent with $z=1/2$, $\nu=1$, and $\alpha=1/2$ for both values of $N$ studied.
The Hermitian clock chain has isolated self-dual critical points in the Potts class for $N=3$ and in the Ashkin-Teller class for $N=4$.
Its extended critical phase appears for $N\ge5$ and is bounded by BKT transitions.
The transitions bounding the non-Hermitian critical phases show power-law scaling with exponents that satisfy hyperscaling.
These exponents and the finite order parameter on approaching the transitions agree with a Pokrovsky-Talapov transition in which space and imaginary time are interchanged.

The low-energy spectrum raises several questions about the effective theory.
The Hamiltonian~\eqref{eq:HIR} describes the lowest levels in every sector using a $c=1$ compact boson with two distinct velocities and imaginary terms for the charge and the winding number.
The higher levels for $N=3$ remain unresolved at the accessible sizes.
We derived the effective Hamiltonian only in the limit $\lambda\to-\infty$ of critical phase I.
In critical phase II the $U(1)$ symmetry is emergent, and the dependence of the scaling dimension on $\lambda$ still lacks an analytical derivation.
Operators that are relevant by power counting fail to open a gap in this phase, which we tentatively attribute to imaginary detuning.
The assignment of the transitions to the Pokrovsky-Talapov class rests on the critical exponents and the behavior of the order parameter.
The Yang-Baxter integrability of the periodic chain may allow an analytical derivation of the low-energy spectrum and the effective Hamiltonian~\cite{LiLiuBatchelor2026}.

The two critical phases share an effective Hamiltonian and have the same critical exponents at their transitions to the ordered phase.
On the real axis the ordered phase separates the two phases, and critical phase II gives way to the disordered phase as $\lambda$ increases.
Critical phase I approaches the free-fermion point as $\lambda$ becomes more negative.
The complex $\lambda$ plane offers a way to investigate whether the two phases are connected.
The unitary transformation $\prod_jZ_j$ maps $X_j\to\omega X_j$ and preserves the bond term, making the spectrum invariant under $\lambda\to\omega\lambda$.
For odd $N$ this invariance makes the negative real axis equivalent to the ray with argument $\pi/N$.
As the argument of $\lambda$ varies from $0$ to $\pi/N$, the parameters in Eq.~\eqref{eq:HIR} could evolve continuously or a phase transition could intervene.

Our analysis focused on chains of even length, for which the ground-state energy is real.
For odd $L$ and $\lambda<0$, exact diagonalization at $L\le13$ shows that the ground state passes through an exceptional point that approaches the transition as $L$ increases.
The relation between this finite-size exceptional point and the transition in the thermodynamic limit remains open.
For $N\ge5$, our calculations were limited to small systems with $N=5$ and $6$, as discussed in Sec.~\ref{sec:exponents}. Also, a controlled treatment of the large-$N$ limit would also extend the heuristic rotor description in Eq.~\eqref{eq:rotor}.

\begin{acknowledgments} 
The authors thank Yuguan Li for discussing the application of the spectral equation as the numerical DMRG benchmark. This work has been supported by Australian Research Council Grant DP240100838.
\end{acknowledgments}
\appendix

\section{Odd $N$ at large negative $\lambda$}
\label{app:XX}
We compare the effective Hamiltonian~\eqref{eq:Hneg} in the limit $\lambda\to-\infty$ with exact diagonalization results for $N=3$, $5$, and $7$.
Table~\ref{tab:XX} lists the two velocities extracted from the neutral levels at momenta $\pm2\pi/L$, along with the real part of the charge gap.
It also gives the deviation of the imaginary part from $-2|\lambda|\sin(\pi/N)$ and the corresponding results for the totally asymmetric XX chain on a ring of the same length.
For all three values of $N$, the deviations from the free-fermion results scale as $1/|\lambda|$.
The corrections at this order conserve the fermion number $N_f$, split the two velocities, and shift $x_c$ away from $1/4$.
For $N=3$, the leading correction gives a velocity splitting of $v_+-v_-\simeq2/(\sqrt3|\lambda|)$.
At the sizes in Table~\ref{tab:XX}, the correction coefficient grows with $N$, so larger $N$ requires larger $|\lambda|$ to reach the same accuracy.
The limiting description is the same for every odd $N$.
In this limit, the states of winding number $w=\pm1$ are the Fermi seas displaced by $\pm2\pi/L$.
They lie at $2\sin(\pi/L)\pm2i\cos(\pi/L)$ above the ground state and carry lattice momentum $\pi$, which distinguishes them from the two real neutral levels at momenta $\pm2\pi/L$ with the same real part.

\begin{table}
\caption{Exact diagonalization results for the approach to the totally asymmetric XX chain for odd $N$. The velocities $v_\pm$ and ${\rm Re}\,\Delta_c$ are reported in units of $2\pi/L$. The last column gives the deviation of ${\rm Im}\,\Delta_c$ from $-2|\lambda|\sin(\pi/N)$. The rows marked ``free'' give the values of Eqs.~\eqref{eq:Hneg} and~\eqref{eq:DcXX} on a ring of the same length.}
\label{tab:XX}
\begin{ruledtabular}
\begin{tabular}{cccccc}
$N$, $L$ & $\lambda$ & $v_-$ & $v_+$ & $L\,{\rm Re}\,\Delta_c/2\pi$ & ${\rm Im}\,\Delta_c+2|\lambda|\sin\frac{\pi}{N}$ \\
\hline
$3$, $10$ & $-2$ & $1.052$ & $1.768$ & $0.340$ & $0.252$ \\
 & $-4$ & $0.996$ & $1.296$ & $0.282$ & $0.094$ \\
 & $-8$ & $0.985$ & $1.127$ & $0.265$ & $0.041$ \\
 & $-16$ & $0.983$ & $1.052$ & $0.258$ & $0.019$ \\
 & $-64$ & $0.983$ & $1.000$ & $0.253$ & $0.005$ \\
 & free & $0.984$ & $0.984$ & $0.252$ & $0$ \\
$5$, $8$ & $-4$ & $0.947$ & $1.435$ & $0.257$ & $0.141$ \\
 & $-16$ & $0.967$ & $1.069$ & $0.254$ & $0.029$ \\
 & $-64$ & $0.973$ & $0.997$ & $0.253$ & $0.007$ \\
 & $-256$ & $0.974$ & $0.980$ & $0.253$ & $0.002$ \\
 & free & $0.974$ & $0.974$ & $0.253$ & $0$ \\
$7$, $6$ & $-16$ & $0.966$ & $1.096$ & $0.255$ & $0.042$ \\
 & $-64$ & $0.958$ & $0.988$ & $0.256$ & $0.009$ \\
 & $-256$ & $0.956$ & $0.963$ & $0.256$ & $0.002$ \\
 & $-1024$ & $0.955$ & $0.957$ & $0.256$ & $0.001$ \\
 & free & $0.955$ & $0.955$ & $0.256$ & $0$ \\
\end{tabular}
\end{ruledtabular}
\end{table}

\section{Low-lying spectrum at the self-dual point}
\label{app:tower}
\begin{figure*}
    \centering
    \includegraphics[width=0.8\linewidth]{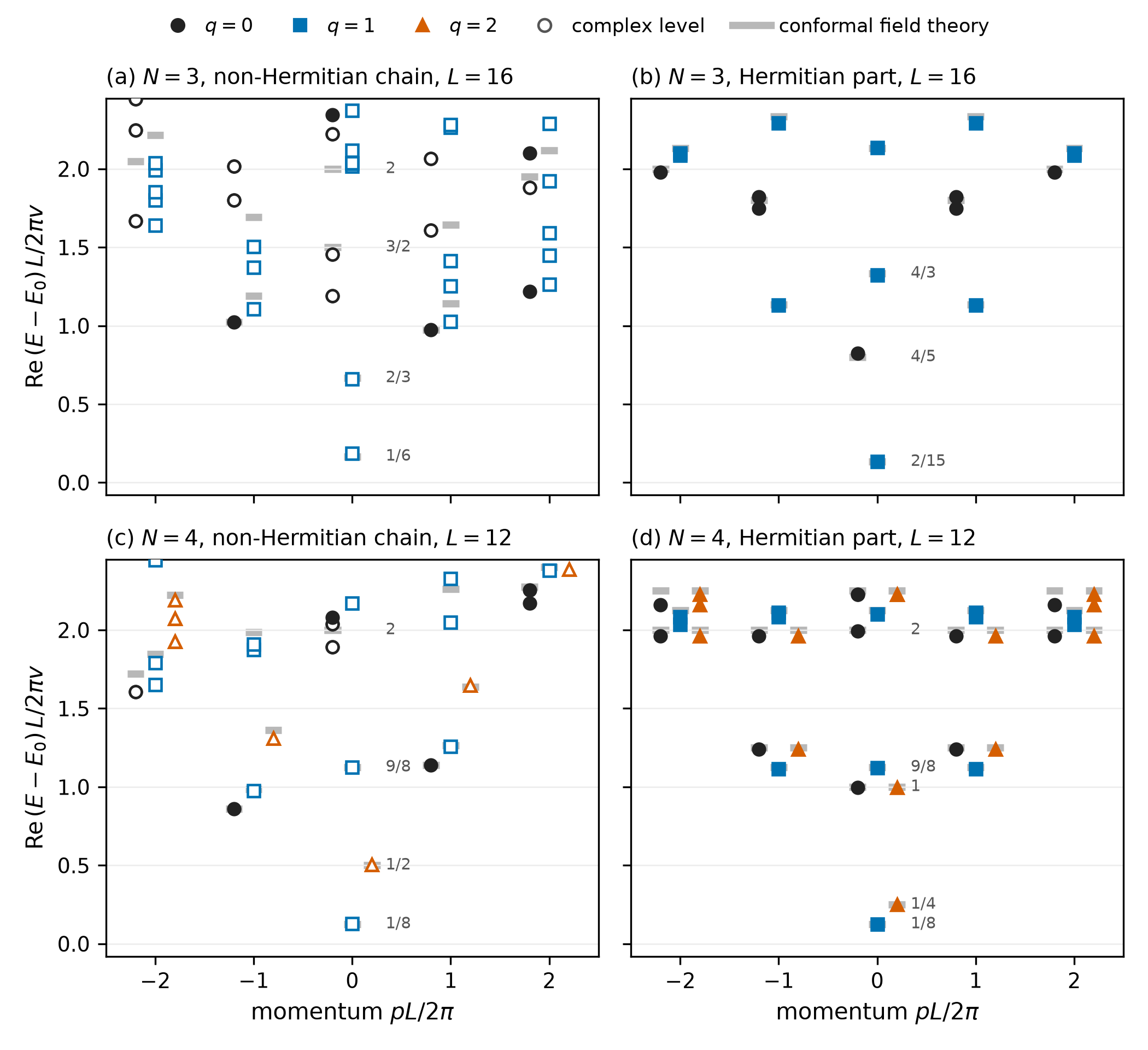}
    \caption{Real parts of the low-lying excitation energies at the self-dual point $\lambda=1$, resolved by charge $q$ and momentum $p$ and expressed in units of $2\pi v/L$. Panels (a) and (c) show the non-Hermitian chain for $N=3$ at $L=16$ and $N=4$ at $L=12$, respectively. The velocity $v=\bar v$ in these panels is extracted from the neutral levels at $p=\pm2\pi/L$. Panels (b) and (d) show the corresponding Hermitian part $(H+H^{\dagger})/2$, with $v=3\sqrt3/4$ and $v=1$, respectively. Filled and open symbols indicate real and complex levels, respectively. The charge sectors are offset horizontally at each momentum for clarity. The gray bars in (a) and (c) give the levels of Eq.~\eqref{eq:HIR} with $x_c=1/(2N)$. In (b) and (d) they give the levels of the three-state Potts model and two Ising chains, respectively. The numerical labels give the values of the gray bars at zero momentum.}
    \label{fig:10}
\end{figure*}

Figure~\ref{fig:10} shows the lowest levels of non-Hermitian $\mathbb{Z}_N$ chain and its Hermitian part $(H+H^{\dagger})/2=\tfrac12H_{\rm herm}(1)$, resolved by charge $q$ and momentum.
We obtained these levels by exact diagonalization at $L=16$ for $N=3$ and at $L=12$ for $N=4$.
We measure the energies relative to the ground state in units of $2\pi v/L$ to compare them directly with scaling dimensions.
The exact velocities for the Hermitian chains are $v=3\sqrt3/4$ for $N=3$ and $v=1$ for $N=4$.
For the non-Hermitian chain we use the mean velocity $\bar v$ from Eq.~\eqref{eq:xc}, extracted from the two neutral levels at momenta $\pm2\pi/L$ at the same $L$.

The Hermitian spectra in Figs.~\ref{fig:10}(b) and \ref{fig:10}(d) are those of the three-state Potts model and two decoupled Ising chains, respectively~\cite{Cardy1986,vonGehlenRittenberg1986}.
All levels are real, and the spectra are symmetric under reversal of the momentum.
The lowest levels include those of the order operator, with dimension $2/15$ for $N=3$ and $1/8$ for $N=4$, with a dimension of $1/4$ in the $q=2$ sector for $N=4$.
The dimensions of the energy operator are $4/5$ and $1$ for $N=3$ and $N=4$, respectively.
In the non-Hermitian spectra of Figs.~\ref{fig:10}(a) and \ref{fig:10}(c), all charged levels and most neutral levels are complex.
The energy operator is absent, and the lowest neutral excitations are the two real levels at momenta $\pm2\pi/L$.
The spectra are asymmetric under momentum reversal, most visibly for $N=4$, where $v_+/v_-=1.32$ at this size.

For $N=4$, the levels agree with Eq.~\eqref{eq:HIR} at $x_c=1/8$.
The lowest levels of charge $n=1$, $2$, and $-3$ occur at $0.128$, $0.505$, and $1.124$, close to the predicted $n^2x_c=1/8$, $1/2$, and $9/8$.
Their imaginary parts are $-0.82$, $-1.61$, and $+2.36$, consistent with $n\mu_I$ for a single $\mu_I\simeq-0.8$.
The first descendants of the level with charge $1$ occur at $0.974$ and $1.257$, close to the predicted $x_c+v_\mp/\bar v=0.987$ and $1.263$.
At zero momentum the neutral sector contains two complex-conjugate pairs at $1.89\pm3.09i$ and $2.04\pm2.92i$ and a real level at $2.08$.
Equation~\eqref{eq:HIR} gives five levels of dimension $2$, comprising the states of charge $\pm4$, the states of winding number $\pm1$, and the product of the two currents.
At the self-dual point, duality exchanges the states of charge $\pm4$ with those of winding number $\pm1$, and the two pairs are the even and odd combinations of these states.
Both pairs have imaginary parts of magnitude close to $4|\mu_I|$, providing evidence for the term $i\tilde\mu_I\hat w$ in Eq.~\eqref{eq:HIR}.

For $N=3$ at $L=16$, only the lowest levels have reached their asymptotic positions, with charged levels at $0.185$ and $0.662$ compared with $1/6$ and $2/3$.
The pairs of charge $\pm3$ and winding number $\pm1$ lie at $1.19$ and $1.45$ instead of $3/2$.
The first descendants of the lowest charged level lie at $1.03$ and $1.11$ instead of $1.14$ and $1.19$.
There is also a real neutral level at $1.22$ and momentum $+4\pi/L$, where Eq.~\eqref{eq:HIR} predicts no level below $1.95$.
In units of $2\pi/L$, this level has energies $2.58$, $2.73$, $2.87$, $3.01$, and $3.15$ at $L=8$, $10$, $12$, $14$, and $16$, respectively.
The energy in these units still grows linearly with $L$, so the available sizes do not allow us to assign the level.

\clearpage

\bibliography{reference}

@article{FradkinKadanoff1980,
  author  = {Fradkin, Eduardo and Kadanoff, Leo P.},
  title   = {Disorder variables and para-fermions in two-dimensional statistical mechanics},
  journal = {Nucl. Phys. B}, volume = {170}, pages = {1--15}, year = {1980},
  doi     = {10.1016/0550-3213(80)90472-1}
}

@article{SolyomPfeuty1981,
  author  = {S{\'o}lyom, J. and Pfeuty, P.},
  title   = {Renormalization-group study of the {Hamiltonian} version of the {Potts} model},
  journal = {Phys. Rev. B}, volume = {24}, pages = {218--229}, year = {1981},
  doi     = {10.1103/PhysRevB.24.218}
}

@article{Wu1982,
  author  = {Wu, F. Y.},
  title   = {The {Potts} model},
  journal = {Rev. Mod. Phys.}, volume = {54}, pages = {235--268}, year = {1982},
  doi     = {10.1103/RevModPhys.54.235}
}

@article{OrtizCobaneraNussinov2012,
  author  = {Ortiz, G. and Cobanera, E. and Nussinov, Z.},
  title   = {Dualities and the phase diagram of the $p$-clock model},
  journal = {Nucl. Phys. B}, volume = {854}, pages = {780--814}, year = {2012},
  doi     = {10.1016/j.nuclphysb.2011.09.012}, eprint = {1108.2276}
}

@article{SunVekuaCobaneraOrtiz2019,
  author  = {Sun, G. and Vekua, T. and Cobanera, E. and Ortiz, G.},
  title   = {Phase transitions in the {$\mathbb{Z}_p$} and {U(1)} clock models},
  journal = {Phys. Rev. B}, volume = {100}, pages = {094428}, year = {2019},
  doi     = {10.1103/PhysRevB.100.094428}, eprint = {1907.09082}
}

@article{FateevZamolodchikov1982,
  author  = {Fateev, V. A. and Zamolodchikov, A. B.},
  title   = {Self-dual solutions of the star-triangle relations in {$Z_N$}-models},
  journal = {Phys. Lett. A}, volume = {92}, pages = {37--39}, year = {1982},
  doi     = {10.1016/0375-9601(82)90736-8}
}

@article{ZamolodchikovFateev1985,
  author  = {Zamolodchikov, A. B. and Fateev, V. A.},
  title   = {Nonlocal (parafermion) currents in two-dimensional conformal quantum field theory and self-dual critical points in {$Z_N$}-symmetric statistical systems},
  journal = {Sov. Phys. JETP}, volume = {62}, pages = {215}, year = {1985},
  note    = {[Zh. Eksp. Teor. Fiz. 89, 380 (1985)]}
}

@article{HowesKadanoffDenNijs1983,
  author  = {Howes, Steven and Kadanoff, Leo P. and den Nijs, Marcel},
  title   = {Quantum model for commensurate-incommensurate transitions},
  journal = {Nucl. Phys. B}, volume = {215}, pages = {169--208}, year = {1983},
  doi     = {10.1016/0550-3213(83)90212-2}
}

@article{FendleySenguptaSachdev2004,
  author  = {Fendley, Paul and Sengupta, K. and Sachdev, Subir},
  title   = {Competing density-wave orders in a one-dimensional hard-boson model},
  journal = {Phys. Rev. B}, volume = {69}, pages = {075106}, year = {2004},
  doi     = {10.1103/PhysRevB.69.075106}, eprint = {cond-mat/0309438}
}

@article{Zhuang2015,
  author  = {Zhuang, Ye and Changlani, Hitesh J. and Tubman, Norm M. and Hughes, Taylor L.},
  title   = {Phase diagram of the {$Z_3$} parafermionic chain with chiral interactions},
  journal = {Phys. Rev. B}, volume = {92}, pages = {035154}, year = {2015},
  doi     = {10.1103/PhysRevB.92.035154}, eprint = {1502.05049}
}

@article{ChepigaMila2019,
  author  = {Chepiga, Natalia and Mila, Fr{\'e}d{\'e}ric},
  title   = {Floating phase versus chiral transition in a {1D} hard-boson model},
  journal = {Phys. Rev. Lett.}, volume = {122}, pages = {017205}, year = {2019},
  doi     = {10.1103/PhysRevLett.122.017205}, eprint = {1808.08990}
}

@article{Fendley2012,
  author  = {Fendley, Paul},
  title   = {Parafermionic edge zero modes in {$Z_n$}-invariant spin chains},
  journal = {J. Stat. Mech.}, pages = {P11020}, year = {2012},
  doi     = {10.1088/1742-5468/2012/11/P11020}, eprint = {1209.0472}
}

@article{Jermyn2014,
  author  = {Jermyn, Adam S. and Mong, Roger S. K. and Alicea, Jason and Fendley, Paul},
  title   = {Stability of zero modes in parafermion chains},
  journal = {Phys. Rev. B}, volume = {90}, pages = {165106}, year = {2014},
  doi     = {10.1103/PhysRevB.90.165106}, eprint = {1407.6376}
}

@article{Bernien2017,
  author  = {Bernien, Hannes and Schwartz, Sylvain and Keesling, Alexander and Levine, Harry and Omran, Ahmed and Pichler, Hannes and Choi, Soonwon and Zibrov, Alexander S. and Endres, Manuel and Greiner, Markus and Vuleti{\'c}, Vladan and Lukin, Mikhail D.},
  title   = {Probing many-body dynamics on a 51-atom quantum simulator},
  journal = {Nature}, volume = {551}, pages = {579--584}, year = {2017},
  doi     = {10.1038/nature24622}, eprint = {1707.04344}
}

@article{Keesling2019,
  author  = {Keesling, Alexander and others},
  title   = {Quantum {Kibble-Zurek} mechanism and critical dynamics on a programmable {Rydberg} simulator},
  journal = {Nature}, volume = {568}, pages = {207}, year = {2019},
  doi     = {10.1038/s41586-019-1070-1}, eprint = {1809.05540}
}

@article{Samajdar2018,
  author  = {Samajdar, Rhine and Choi, Soonwon and Pichler, Hannes and Lukin, Mikhail D. and Sachdev, Subir},
  title   = {Numerical study of the chiral {$\mathbb{Z}_3$} quantum phase transition in one spatial dimension},
  journal = {Phys. Rev. A}, volume = {98}, pages = {023614}, year = {2018},
  doi     = {10.1103/PhysRevA.98.023614}, eprint = {1806.01867}
}

@article{Whitsitt2018,
  author  = {Whitsitt, Seth and Samajdar, Rhine and Sachdev, Subir},
  title   = {Quantum field theory for the chiral clock transition in one spatial dimension},
  journal = {Phys. Rev. B}, volume = {98}, pages = {205118}, year = {2018},
  doi     = {10.1103/PhysRevB.98.205118}, eprint = {1808.07056}
}

@article{ChepigaMila2021,
  author  = {Chepiga, Natalia and Mila, Fr{\'e}d{\'e}ric},
  title   = {Kibble-Zurek exponent and chiral transition of the period-4 phase of {Rydberg} chains},
  journal = {Nat. Commun.}, volume = {12}, pages = {414}, year = {2021},
  doi     = {10.1038/s41467-020-20641-y}, eprint = {2001.06698}
}

@article{Kogut1979,
  author  = {Kogut, John B.},
  title   = {An introduction to lattice gauge theory and spin systems},
  journal = {Rev. Mod. Phys.}, volume = {51}, pages = {659--713}, year = {1979},
  doi     = {10.1103/RevModPhys.51.659}
}

@article{Jose1977,
  author  = {Jos{\'e}, Jorge V. and Kadanoff, Leo P. and Kirkpatrick, Scott and Nelson, David R.},
  title   = {Renormalization, vortices, and symmetry-breaking perturbations in the two-dimensional planar model},
  journal = {Phys. Rev. B}, volume = {16}, pages = {1217--1241}, year = {1977},
  doi     = {10.1103/PhysRevB.16.1217}
}

@article{Elitzur1979,
  author  = {Elitzur, S. and Pearson, R. B. and Shigemitsu, J.},
  title   = {Phase structure of discrete {Abelian} spin and gauge systems},
  journal = {Phys. Rev. D}, volume = {19}, pages = {3698--3714}, year = {1979},
  doi     = {10.1103/PhysRevD.19.3698}
}

@article{Ostlund1981,
  author  = {Ostlund, S.},
  title   = {Incommensurate and commensurate phases in asymmetric clock models},
  journal = {Phys. Rev. B}, volume = {24}, pages = {398--405}, year = {1981},
  doi     = {10.1103/PhysRevB.24.398}
}

@article{Huse1981,
  author  = {Huse, David A.},
  title   = {Simple three-state model with infinitely many phases},
  journal = {Phys. Rev. B}, volume = {24}, pages = {5180--5194}, year = {1981},
  doi     = {10.1103/PhysRevB.24.5180}
}

@article{HuseFisher1984,
  author  = {Huse, David A. and Fisher, Michael E.},
  title   = {Commensurate melting, domain walls, and dislocations},
  journal = {Phys. Rev. B}, volume = {29}, pages = {239--270}, year = {1984},
  doi     = {10.1103/PhysRevB.29.239}
}

@article{AuYang1987,
  author  = {Au-Yang, Helen and McCoy, Barry M. and Perk, Jacques H. H. and Tang, Shuang and Yan, Mu-Lin},
  title   = {Commuting transfer matrices in the chiral {Potts} models: solutions of star-triangle equations with genus $>1$},
  journal = {Phys. Lett. A}, volume = {123}, pages = {219--223}, year = {1987},
  doi     = {10.1016/0375-9601(87)90065-X}
}

@article{BaxterPerkAuYang1988,
  author  = {Baxter, R. J. and Perk, J. H. H. and Au-Yang, H.},
  title   = {New solutions of the star-triangle relations for the chiral {Potts} model},
  journal = {Phys. Lett. A}, volume = {128}, pages = {138--142}, year = {1988},
  doi     = {10.1016/0375-9601(88)90896-1}
}

@article{Oshikawa2000,
  author  = {Oshikawa, Masaki},
  title   = {Ordered phase and scaling in {$Z_n$} models and the three-state antiferromagnetic {Potts} model in three dimensions},
  journal = {Phys. Rev. B}, volume = {61}, pages = {3430--3434}, year = {2000},
  doi     = {10.1103/PhysRevB.61.3430}, eprint = {cond-mat/9907388}
}

@article{LouSandvikBalents2007,
  author  = {Lou, Jie and Sandvik, Anders W. and Balents, Leon},
  title   = {Emergence of {U(1)} symmetry in the {3D} {XY} model with {$Z_q$} anisotropy},
  journal = {Phys. Rev. Lett.}, volume = {99}, pages = {207203}, year = {2007},
  doi     = {10.1103/PhysRevLett.99.207203}, eprint = {0704.1472}
}

@article{ShaoGuoSandvik2020,
  author  = {Shao, Hui and Guo, Wenan and Sandvik, Anders W.},
  title   = {Monte {Carlo} renormalization flows in the space of relevant and irrelevant operators: application to three-dimensional clock models},
  journal = {Phys. Rev. Lett.}, volume = {124}, pages = {080602}, year = {2020},
  doi     = {10.1103/PhysRevLett.124.080602}, eprint = {1905.13640}
}

@article{PatilShaoSandvik2021,
  author  = {Patil, Pranay and Shao, Hui and Sandvik, Anders W.},
  title   = {Unconventional {U(1)} to {$Z_q$} crossover in quantum and classical $q$-state clock models},
  journal = {Phys. Rev. B}, volume = {103}, pages = {054418}, year = {2021},
  doi     = {10.1103/PhysRevB.103.054418}, eprint = {2009.03249}
}

@article{SchultzMattisLieb1964,
  author  = {Schultz, T. D. and Mattis, D. C. and Lieb, E. H.},
  title   = {Two-dimensional {Ising} model as a soluble problem of many fermions},
  journal = {Rev. Mod. Phys.}, volume = {36}, pages = {856--871}, year = {1964},
  doi     = {10.1103/RevModPhys.36.856}
}

@article{Pfeuty1970,
  author  = {Pfeuty, Pierre},
  title   = {The one-dimensional {Ising} model with a transverse field},
  journal = {Ann. Phys.}, volume = {57}, pages = {79--90}, year = {1970},
  doi     = {10.1016/0003-4916(70)90270-8}
}

@article{Fendley2014,
  author  = {Fendley, Paul},
  title   = {Free parafermions},
  journal = {J. Phys. A: Math. Theor.}, volume = {47}, pages = {075001}, year = {2014},
  doi     = {10.1088/1751-8113/47/7/075001}, eprint = {1310.6049}
}

@article{BazhanovStroganov1990,
  author  = {Bazhanov, V. V. and Stroganov, Yu. G.},
  title   = {Chiral {Potts} model as a descendant of the six-vertex model},
  journal = {J. Stat. Phys.}, volume = {59}, pages = {799--817}, year = {1990},
  doi     = {10.1007/BF01025851}
}

@article{BaxterBazhanovPerk1990,
  author  = {Baxter, R. J. and Bazhanov, V. V. and Perk, J. H. H.},
  title   = {Functional relations for transfer matrices of the chiral {Potts} model},
  journal = {Int. J. Mod. Phys. B}, volume = {4}, pages = {803--870}, year = {1990},
  doi     = {10.1142/S0217979290000395}
}

@misc{AuYangPerk2016,
  author = {Au-Yang, Helen and Perk, Jacques H. H.},
  title  = {Parafermions in the tau-2 model {II}},
  year   = {2016}, eprint = {1606.06319}, archivePrefix = {arXiv}
}

@article{Baxter1989PLA,
  author  = {Baxter, R. J.},
  title   = {A simple solvable {$Z_N$} {Hamiltonian}},
  journal = {Phys. Lett. A}, volume = {140}, pages = {155--157}, year = {1989},
  doi     = {10.1016/0375-9601(89)90884-0}
}

@article{Baxter1989JSP,
  author  = {Baxter, R. J.},
  title   = {Superintegrable chiral {Potts} model: thermodynamic properties, an ``inverse'' model, and a simple associated {Hamiltonian}},
  journal = {J. Stat. Phys.}, volume = {57}, pages = {1--39}, year = {1989},
  doi     = {10.1007/BF01023632}
}

@article{Baxter2014,
  author  = {Baxter, R. J.},
  title   = {The $\tau_2$ model and parafermions},
  journal = {J. Phys. A: Math. Theor.}, volume = {47}, pages = {315001}, year = {2014},
  doi     = {10.1088/1751-8113/47/31/315001}, eprint = {1310.7074}
}

@article{AuYangPerk2014,
  author  = {Au-Yang, Helen and Perk, Jacques H. H.},
  title   = {Parafermions in the tau-2 model},
  journal = {J. Phys. A: Math. Theor.}, volume = {47}, pages = {315002}, year = {2014},
  doi     = {10.1088/1751-8113/47/31/315002}, eprint = {1402.0061}
}

@article{HenryBatchelor2023,
  author  = {Henry, Robert A. and Batchelor, Murray T.},
  title   = {Exceptional points in the {Baxter-Fendley} free parafermion model},
  journal = {SciPost Phys.}, volume = {15}, pages = {016}, year = {2023},
  doi     = {10.21468/SciPostPhys.15.1.016}, eprint = {2301.11031}
}

@article{BatchelorHenryLu2023,
  author  = {Batchelor, Murray T. and Henry, Robert A. and Lu, Xilin},
  title   = {A brief history of free parafermions},
  journal = {AAPPS Bull.}, volume = {33}, pages = {29}, year = {2023},
  doi     = {10.1007/s43673-023-00105-3}, eprint = {2311.04582}
}

@article{AlcarazPimenta2020a,
  author  = {Alcaraz, Francisco C. and Pimenta, Rodrigo A.},
  title   = {Free fermionic and parafermionic quantum spin chains with multispin interactions},
  journal = {Phys. Rev. B}, volume = {102}, pages = {121101}, year = {2020},
  doi     = {10.1103/PhysRevB.102.121101}, eprint = {2005.14622}
}

@article{AlcarazPimenta2021,
  author  = {Alcaraz, Francisco C. and Pimenta, Rodrigo A.},
  title   = {Free-parafermionic {$Z(N)$} and free-fermionic {$XY$} quantum chains},
  journal = {Phys. Rev. E}, volume = {104}, pages = {054121}, year = {2021},
  doi     = {10.1103/PhysRevE.104.054121}, eprint = {2108.04372}
}

@article{Fendley2019,
  author  = {Fendley, Paul},
  title   = {Free fermions in disguise},
  journal = {J. Phys. A: Math. Theor.}, volume = {52}, pages = {335002}, year = {2019},
  doi     = {10.1088/1751-8121/ab305d}, eprint = {1901.08078}
}

@article{ElmanChapmanFlammia2021,
  author  = {Elman, Samuel J. and Chapman, Adrian and Flammia, Steven T.},
  title   = {Free fermions behind the disguise},
  journal = {Commun. Math. Phys.}, volume = {388}, pages = {969--1003}, year = {2021},
  doi     = {10.1007/s00220-021-04220-w}, eprint = {2012.07857}
}

@article{AlcarazBatchelorLiu2017,
  author  = {Alcaraz, Francisco C. and Batchelor, Murray T. and Liu, Zi-Zhong},
  title   = {Energy spectrum and critical exponents of the free parafermion {$Z_N$} spin chain},
  journal = {J. Phys. A: Math. Theor.}, volume = {50}, pages = {16LT03}, year = {2017},
  doi     = {10.1088/1751-8121/aa645a}, eprint = {1612.02617}
}

@article{AshidaGongUeda2020,
  author  = {Ashida, Yuto and Gong, Zongping and Ueda, Masahito},
  title   = {Non-{Hermitian} physics},
  journal = {Adv. Phys.}, volume = {69}, pages = {249--435}, year = {2020},
  doi     = {10.1080/00018732.2021.1876991}, eprint = {2006.01837}
}

@article{Kawabata2019,
  author  = {Kawabata, Kohei and Shiozaki, Ken and Ueda, Masahito and Sato, Masatoshi},
  title   = {Symmetry and topology in non-{Hermitian} physics},
  journal = {Phys. Rev. X}, volume = {9}, pages = {041015}, year = {2019},
  doi     = {10.1103/PhysRevX.9.041015}, eprint = {1812.09133}
}

@article{AlcarazBatchelor2018,
  author  = {Alcaraz, Francisco C. and Batchelor, Murray T.},
  title   = {Anomalous bulk behaviour in the free parafermion {Z(N)} spin chain},
  journal = {Phys. Rev. E}, volume = {97}, pages = {062118}, year = {2018},
  doi     = {10.1103/PhysRevE.97.062118}, eprint = {1802.04453}
}

@misc{FengChen2026,
  author        = {Feng, Xu and Chen, Shu},
  title         = {Boundaryless non-{Hermitian} skin effect and exceptional points in the {Baxter--Fendley} {$Z_N$} spin chain},
  year          = {2026},
  eprint        = {2611.37401},
  archivePrefix = {arXiv}
}

@misc{LiLiuBatchelor2026,
  author        = {Li, Yuguan and Liu, D. C. and Batchelor, Murray T.},
  title         = {Exact Matching-Polynomial Solution of the Periodic {Baxter-Fendley} {$Z_N$} Clock Chain},
  year          = {2026},
  eprint        = {2608.18633},
  archivePrefix = {arXiv},
  note          = {v2}
}

@article{CamposVenuti2007,
  author  = {Campos Venuti, Lorenzo and Zanardi, Paolo},
  title   = {Quantum critical scaling of the geometric tensors},
  journal = {Phys. Rev. Lett.},
  volume  = {99},
  pages   = {095701},
  year    = {2007},
  doi     = {10.1103/PhysRevLett.99.095701},
  eprint  = {0705.2211}
}

@article{Tzeng2021,
  author  = {Tzeng, Yu-Chin and Ju, Chia-Yi and Chen, Guang-Yin and Huang, Wen-Min},
  title   = {Hunting for the non-{Hermitian} exceptional points with fidelity susceptibility},
  journal = {Phys. Rev. Research}, volume = {3}, pages = {013015}, year = {2021},
  doi     = {10.1103/PhysRevResearch.3.013015}, eprint = {2009.07070}
}

@article{Tu2023,
  author  = {Tu, Yi-Ting and Jang, Iksu and Chang, Po-Yao and Tzeng, Yu-Chin},
  title   = {General properties of fidelity in non-{Hermitian} quantum systems with {PT} symmetry},
  journal = {Quantum},
  volume  = {7},
  pages   = {960},
  year    = {2023},
  doi     = {10.22331/q-2023-03-23-960},
  eprint  = {2203.01834}
}

@article{PokrovskyTalapov1979,
  author  = {Pokrovsky, V. L. and Talapov, A. L.},
  title   = {Ground state, spectrum, and phase diagram of two-dimensional incommensurate crystals},
  journal = {Phys. Rev. Lett.}, volume = {42}, pages = {65--67}, year = {1979},
  doi     = {10.1103/PhysRevLett.42.65}
}

@article{Schulz1980,
  author  = {Schulz, H. J.},
  title   = {Critical behavior of commensurate-incommensurate phase transitions in two dimensions},
  journal = {Phys. Rev. B}, volume = {22}, pages = {5274--5277}, year = {1980},
  doi     = {10.1103/PhysRevB.22.5274}
}

@article{Kim1997,
  author  = {Kim, Doochul},
  title   = {Asymmetric {XXZ} chain at the antiferromagnetic transition: spectra and partition functions},
  journal = {J. Phys. A: Math. Gen.},
  volume  = {30},
  pages   = {3817--3836},
  year    = {1997},
  doi     = {10.1088/0305-4470/30/11/013},
  eprint  = {cond-mat/9610169}
}

@article{CalabreseCardy2004,
  author  = {Calabrese, Pasquale and Cardy, John},
  title   = {Entanglement entropy and quantum field theory},
  journal = {J. Stat. Mech.}, pages = {P06002}, year = {2004},
  doi     = {10.1088/1742-5468/2004/06/P06002}, eprint = {hep-th/0405152}
}

@article{Couvreur2017,
  author  = {Couvreur, Romain and Jacobsen, Jesper Lykke and Saleur, Hubert},
  title   = {Entanglement in nonunitary quantum critical spin chains},
  journal = {Phys. Rev. Lett.}, volume = {119}, pages = {040601}, year = {2017},
  doi     = {10.1103/PhysRevLett.119.040601}, eprint = {1611.08506}
}

@article{TuTzengChang2022,
  author  = {Tu, Yi-Ting and Tzeng, Yu-Chin and Chang, Po-Yao},
  title   = {R{\'e}nyi entropies and negative central charges in non-{Hermitian} quantum systems},
  journal = {SciPost Phys.}, volume = {12}, pages = {194}, year = {2022},
  doi     = {10.21468/SciPostPhys.12.6.194}, eprint = {2107.13006}
}

@article{White1992,
  author  = {White, Steven R.},
  title   = {Density matrix formulation for quantum renormalization groups},
  journal = {Phys. Rev. Lett.}, volume = {69}, pages = {2863--2866}, year = {1992},
  doi     = {10.1103/PhysRevLett.69.2863}
}

@article{schollwock2011dmrg,
  author  = {Schollw{\"o}ck, Ulrich},
  title   = {The density-matrix renormalization group in the age of matrix product states},
  journal = {Ann. Phys.}, volume = {326}, pages = {96--192}, year = {2011},
  doi     = {10.1016/j.aop.2010.09.012}, eprint = {1008.3477}
}

@article{fishman2022itensor,
  author  = {Fishman, Matthew and White, Steven R. and Stoudenmire, E. Miles},
  title   = {The {ITensor} software library for tensor network calculations},
  journal = {SciPost Phys. Codebases}, pages = {4}, year = {2022},
  doi     = {10.21468/SciPostPhysCodeb.4}, eprint = {2007.14822}
}

@article{Mostafazadeh2002,
  author  = {Mostafazadeh, Ali},
  title   = {Pseudo-{Hermiticity} versus {PT} symmetry: the necessary condition for the reality of the spectrum of a non-{Hermitian} {Hamiltonian}},
  journal = {J. Math. Phys.}, volume = {43}, pages = {205--214}, year = {2002},
  doi     = {10.1063/1.1418246}, eprint = {math-ph/0107001}
}

@article{vonGehlen1991,
  author  = {von Gehlen, G.},
  title   = {Critical and off-critical conformal analysis of the {Ising} quantum chain in an imaginary field},
  journal = {J. Phys. A: Math. Gen.}, volume = {24}, pages = {5371--5399}, year = {1991},
  doi     = {10.1088/0305-4470/24/22/021}
}

@article{CastroAlvaredoFring2009,
  author  = {Castro-Alvaredo, Olalla A. and Fring, Andreas},
  title   = {A spin chain model with non-{Hermitian} interaction: the {Ising} quantum spin chain in an imaginary field},
  journal = {J. Phys. A: Math. Theor.}, volume = {42}, pages = {465211}, year = {2009},
  doi     = {10.1088/1751-8113/42/46/465211}, eprint = {0906.4070}
}

@article{AshidaFurukawaUeda2017,
  author  = {Ashida, Yuto and Furukawa, Shunsuke and Ueda, Masahito},
  title   = {Parity-time-symmetric quantum critical phenomena},
  journal = {Nat. Commun.}, volume = {8}, pages = {15791}, year = {2017},
  doi     = {10.1038/ncomms15791}, eprint = {1611.00396}
}

@article{ChangYouWenRyu2020,
  author  = {Chang, Po-Yao and You, Jhih-Shih and Wen, Xueda and Ryu, Shinsei},
  title   = {Entanglement spectrum and entropy in topological non-{Hermitian} systems and nonunitary conformal field theory},
  journal = {Phys. Rev. Research}, volume = {2}, pages = {033069}, year = {2020},
  doi     = {10.1103/PhysRevResearch.2.033069}, eprint = {1909.01346}
}

@article{Yamamoto2022,
  author  = {Yamamoto, Kazuki and Nakagawa, Masaya and Tezuka, Masaki and Ueda, Masahito and Kawakami, Norio},
  title   = {Universal properties of dissipative {Tomonaga-Luttinger} liquids: Case study of a non-{Hermitian} {XXZ} spin chain},
  journal = {Phys. Rev. B}, volume = {105}, pages = {205125}, year = {2022},
  doi     = {10.1103/PhysRevB.105.205125}, eprint = {2112.12467}
}

@article{KawabataShiozakiRyu2022,
  author  = {Kawabata, Kohei and Shiozaki, Ken and Ryu, Shinsei},
  title   = {Many-body topology of non-{Hermitian} systems},
  journal = {Phys. Rev. B}, volume = {105}, pages = {165137}, year = {2022},
  doi     = {10.1103/PhysRevB.105.165137}, eprint = {2202.02548}
}

@article{Lu2024,
  author  = {Lu, Chao-Ze and Deng, Xiaolong and Kou, Su-Peng and Sun, Gaoyong},
  title   = {Many-body phase transitions in a non-{Hermitian} {Ising} chain},
  journal = {Phys. Rev. B}, volume = {110}, pages = {014441}, year = {2024},
  doi     = {10.1103/PhysRevB.110.014441}, eprint = {2311.11251}
}

@article{Yu2025,
  author  = {Zhang, Ling-Feng and Yu, Wing Chi},
  title   = {Probing phase transitions in non-{Hermitian} systems with quantum entanglement},
  journal = {Phys. Rev. B}, volume = {112}, pages = {144308}, year = {2025},
  doi     = {10.1103/26jz-zmsv}, eprint = {2509.25703}
}

@article{Affleck1986,
  author  = {Affleck, Ian},
  title   = {Universal term in the free energy at a critical point and the conformal anomaly},
  journal = {Phys. Rev. Lett.}, volume = {56}, pages = {746--748}, year = {1986},
  doi     = {10.1103/PhysRevLett.56.746}
}

@article{AlbertiniDahmenWehefritz1996,
  author  = {Albertini, Giuseppe and Dahmen, Silvio Renato and Wehefritz, Birgit},
  title   = {Phase diagram of the non-{Hermitian} asymmetric {XXZ} spin chain},
  journal = {J. Phys. A: Math. Gen.}, volume = {29}, pages = {L369--L376}, year = {1996},
  doi     = {10.1088/0305-4470/29/15/001}, eprint = {cond-mat/9509026}
}

@article{AlbertiniMcCoyPerkTang1989,
  author  = {Albertini, Giuseppe and McCoy, Barry M. and Perk, Jacques H. H. and Tang, Shuang},
  title   = {Excitation spectrum and order parameter for the integrable {N}-state chiral {Potts} model},
  journal = {Nucl. Phys. B}, volume = {314}, pages = {741--763}, year = {1989},
  doi     = {10.1016/0550-3213(89)90415-X}
}

@article{Albuquerque2010,
  author  = {Albuquerque, A. Fabricio and Alet, Fabien and Sire, Cl{\'e}ment and Capponi, Sylvain},
  title   = {Quantum critical scaling of fidelity susceptibility},
  journal = {Phys. Rev. B}, volume = {81}, pages = {064418}, year = {2010},
  doi     = {10.1103/PhysRevB.81.064418}, eprint = {0912.2689}
}

@article{Bak1982,
  author  = {Bak, P.},
  title   = {Commensurate phases, incommensurate phases and the devil's staircase},
  journal = {Rep. Prog. Phys.}, volume = {45}, pages = {587--629}, year = {1982},
  doi     = {10.1088/0034-4885/45/6/001}
}

@article{Baxter1988superintegrable,
  author  = {Baxter, R. J.},
  title   = {The superintegrable chiral {Potts} model},
  journal = {Phys. Lett. A}, volume = {133}, pages = {185--189}, year = {1988},
  doi     = {10.1016/0375-9601(88)91014-6}
}

@article{BenderBoettcher1998,
  author  = {Bender, Carl M. and Boettcher, Stefan},
  title   = {Real spectra in non-{Hermitian} {Hamiltonians} having {PT} symmetry},
  journal = {Phys. Rev. Lett.}, volume = {80}, pages = {5243--5246}, year = {1998},
  doi     = {10.1103/PhysRevLett.80.5243}, eprint = {physics/9712001}
}

@article{Berezinskii1971,
  author  = {Berezinskii, V. L.},
  title   = {Destruction of long-range order in one-dimensional and two-dimensional systems having a continuous symmetry group. {I}. {Classical} systems},
  journal = {Sov. Phys. JETP}, volume = {32}, pages = {493--500}, year = {1971}
}

@article{Bianchini2015,
  author  = {Bianchini, D. and Castro-Alvaredo, O. A. and Doyon, B. and Levi, E. and Ravanini, F.},
  title   = {Entanglement entropy of non-unitary conformal field theory},
  journal = {J. Phys. A: Math. Theor.}, volume = {48}, pages = {04FT01}, year = {2015},
  doi     = {10.1088/1751-8113/48/4/04FT01}, eprint = {1405.2804}
}

@article{BloteCardyNightingale1986,
  author  = {Bl{\"o}te, H. W. J. and Cardy, John L. and Nightingale, M. P.},
  title   = {Conformal invariance, the central charge, and universal finite-size amplitudes at criticality},
  journal = {Phys. Rev. Lett.}, volume = {56}, pages = {742--745}, year = {1986},
  doi     = {10.1103/PhysRevLett.56.742}
}

@article{Brody2014,
  author  = {Brody, Dorje C.},
  title   = {Biorthogonal quantum mechanics},
  journal = {J. Phys. A: Math. Theor.}, volume = {47}, pages = {035305}, year = {2014},
  doi     = {10.1088/1751-8113/47/3/035305}, eprint = {1308.2609}
}

@article{CobaneraOrtizNussinov2011,
  author  = {Cobanera, Emilio and Ortiz, Gerardo and Nussinov, Zohar},
  title   = {The bond-algebraic approach to dualities},
  journal = {Adv. Phys.}, volume = {60}, pages = {679--798}, year = {2011},
  doi     = {10.1080/00018732.2011.619814}, eprint = {1103.2776}
}

@article{FradkinSusskind1978,
  author  = {Fradkin, Eduardo and Susskind, Leonard},
  title   = {Order and disorder in gauge systems and magnets},
  journal = {Phys. Rev. D}, volume = {17}, pages = {2637--2658}, year = {1978},
  doi     = {10.1103/PhysRevD.17.2637}
}

@article{Gu2010,
  author  = {Gu, Shi-Jian},
  title   = {Fidelity approach to quantum phase transitions},
  journal = {Int. J. Mod. Phys. B}, volume = {24}, pages = {4371}, year = {2010},
  doi     = {10.1142/S0217979210056335}, eprint = {0811.3127}
}

@article{GwaSpohn1992,
  author  = {Gwa, Leh-Hun and Spohn, Herbert},
  title   = {Six-vertex model, roughened surfaces, and an asymmetric spin {Hamiltonian}},
  journal = {Phys. Rev. Lett.}, volume = {68}, pages = {725--728}, year = {1992},
  doi     = {10.1103/PhysRevLett.68.725}
}

@article{HaldaneBakBohr1983,
  author  = {Haldane, F. D. M. and Bak, P. and Bohr, T.},
  title   = {Phase diagrams of surface structures from {Bethe}-ansatz solutions of the quantum sine-{Gordon} model},
  journal = {Phys. Rev. B}, volume = {28}, pages = {2743--2745}, year = {1983},
  doi     = {10.1103/PhysRevB.28.2743}
}

@article{HatanoNelson1996,
  author  = {Hatano, Naomichi and Nelson, David R.},
  title   = {Localization transitions in non-{Hermitian} quantum mechanics},
  journal = {Phys. Rev. Lett.}, volume = {77}, pages = {570--573}, year = {1996},
  doi     = {10.1103/PhysRevLett.77.570}, eprint = {cond-mat/9603165}
}

@article{Holzhey1994,
  author  = {Holzhey, C. and Larsen, F. and Wilczek, F.},
  title   = {Geometric and renormalized entropy in conformal field theory},
  journal = {Nucl. Phys. B}, volume = {424}, pages = {443--467}, year = {1994},
  doi     = {10.1016/0550-3213(94)90402-2}, eprint = {hep-th/9403108}
}

@article{HuseFisher1982,
  author  = {Huse, David A. and Fisher, Michael E.},
  title   = {Domain walls and the melting of commensurate surface phases},
  journal = {Phys. Rev. Lett.}, volume = {49}, pages = {793--796}, year = {1982},
  doi     = {10.1103/PhysRevLett.49.793}
}

@article{Kim1995,
  author  = {Kim, Doochul},
  title   = {Bethe ansatz solution for crossover scaling functions of the asymmetric {XXZ} chain and the {Kardar-Parisi-Zhang}-type growth model},
  journal = {Phys. Rev. E}, volume = {52}, pages = {3512--3524}, year = {1995},
  doi     = {10.1103/PhysRevE.52.3512}, eprint = {cond-mat/9503169}
}

@article{Kosterlitz1974,
  author  = {Kosterlitz, J. M.},
  title   = {The critical properties of the two-dimensional xy model},
  journal = {J. Phys. C: Solid State Phys.}, volume = {7}, pages = {1046--1060}, year = {1974},
  doi     = {10.1088/0022-3719/7/6/005}
}

@article{KosterlitzThouless1973,
  author  = {Kosterlitz, J. M. and Thouless, D. J.},
  title   = {Ordering, metastability and phase transitions in two-dimensional systems},
  journal = {J. Phys. C: Solid State Phys.}, volume = {6}, pages = {1181--1203}, year = {1973},
  doi     = {10.1088/0022-3719/6/7/010}
}

@book{Sachdev2011,
  author    = {Sachdev, Subir},
  title     = {Quantum Phase Transitions},
  edition   = {2nd},
  publisher = {Cambridge University Press}, year = {2011},
  doi       = {10.1017/CBO9780511973765}
}

@article{SunTangKou2022,
  author  = {Sun, Gaoyong and Tang, Jia-Chen and Kou, Su-Peng},
  title   = {Biorthogonal quantum criticality in non-{Hermitian} many-body systems},
  journal = {Front. Phys.}, volume = {17}, pages = {33502}, year = {2022},
  doi     = {10.1007/s11467-021-1126-1}, eprint = {2009.11183}
}

@article{Tang2024,
  author  = {Tang, Yin and Ma, Han and Tang, Qicheng and He, Yin-Chen and Zhu, W.},
  title   = {Reclaiming the lost conformality in a non-{Hermitian} quantum 5-state {Potts} model},
  journal = {Phys. Rev. Lett.}, volume = {133}, pages = {076504}, year = {2024},
  doi     = {10.1103/PhysRevLett.133.076504}, eprint = {2403.00852}
}

@article{Vidal2003,
  author  = {Vidal, G. and Latorre, J. I. and Rico, E. and Kitaev, A.},
  title   = {Entanglement in quantum critical phenomena},
  journal = {Phys. Rev. Lett.}, volume = {90}, pages = {227902}, year = {2003},
  doi     = {10.1103/PhysRevLett.90.227902}, eprint = {quant-ph/0211074}
}

@article{YouLiGu2007,
  author  = {You, Wen-Long and Li, Ying-Wai and Gu, Shi-Jian},
  title   = {Fidelity, dynamic structure factor, and susceptibility in critical phenomena},
  journal = {Phys. Rev. E}, volume = {76}, pages = {022101}, year = {2007},
  doi     = {10.1103/PhysRevE.76.022101}, eprint = {quant-ph/0701077}
}

@article{Baxter2005,
  author  = {Baxter, R. J.},
  title   = {Derivation of the order parameter of the chiral {Potts} model},
  journal = {Phys. Rev. Lett.},
  volume  = {94},
  pages   = {130602},
  year    = {2005},
  doi     = {10.1103/PhysRevLett.94.130602}
}

@article{Cardy1984,
  author  = {Cardy, J. L.},
  title   = {Conformal invariance and universality in finite-size scaling},
  journal = {J. Phys. A: Math. Gen.},
  volume  = {17},
  pages   = {L385--L387},
  year    = {1984},
  doi     = {10.1088/0305-4470/17/7/003}
}

@article{Cardy1986,
  author  = {Cardy, John L.},
  title   = {Operator content of two-dimensional conformally invariant theories},
  journal = {Nucl. Phys. B},
  volume  = {270},
  pages   = {186--204},
  year    = {1986},
  doi     = {10.1016/0550-3213(86)90552-3}
}

@article{AlcarazBarberBatchelor1987,
  author  = {Alcaraz, Francisco C. and Barber, Michael N. and Batchelor, Murray T.},
  title   = {Conformal invariance and the spectrum of the {XXZ} chain},
  journal = {Phys. Rev. Lett.},
  volume  = {58},
  pages   = {771--774},
  year    = {1987},
  doi     = {10.1103/PhysRevLett.58.771}
}

@article{AlcarazBarberBatchelor1988,
  author  = {Alcaraz, Francisco C. and Barber, Michael N. and Batchelor, Murray T.},
  title   = {Conformal invariance, the {XXZ} chain and the operator content of two-dimensional critical systems},
  journal = {Ann. Phys.},
  volume  = {182},
  pages   = {280--343},
  year    = {1988},
  doi     = {10.1016/0003-4916(88)90015-2}
}

@article{Dotsenko1984,
  author  = {Dotsenko, Vl. S.},
  title   = {Critical behaviour and associated conformal algebra of the {$Z_3$} {Potts} model},
  journal = {Nucl. Phys. B},
  volume  = {235},
  pages   = {54--74},
  year    = {1984},
  doi     = {10.1016/0550-3213(84)90148-2}
}

@article{vonGehlenRittenberg1986,
  author  = {von Gehlen, G. and Rittenberg, V.},
  title   = {Operator content of the three-state {Potts} quantum chain},
  journal = {J. Phys. A: Math. Gen.},
  volume  = {19},
  pages   = {L625--L629},
  year    = {1986},
  doi     = {10.1088/0305-4470/19/10/013}
}

@article{KohmotoDenNijsKadanoff1981,
  author  = {Kohmoto, Mahito and den Nijs, Marcel and Kadanoff, Leo P.},
  title   = {Hamiltonian studies of the $d=2$ {Ashkin-Teller} model},
  journal = {Phys. Rev. B},
  volume  = {24},
  pages   = {5229--5241},
  year    = {1981},
  doi     = {10.1103/PhysRevB.24.5229}
}

@article{KramersWannier1941,
  author  = {Kramers, H. A. and Wannier, G. H.},
  title   = {Statistics of the two-dimensional ferromagnet. {Part I}},
  journal = {Phys. Rev.},
  volume  = {60},
  pages   = {252--262},
  year    = {1941},
  doi     = {10.1103/PhysRev.60.252}
}

@article{FisherBarber1972,
  author  = {Fisher, Michael E. and Barber, Michael N.},
  title   = {Scaling theory for finite-size effects in the critical region},
  journal = {Phys. Rev. Lett.},
  volume  = {28},
  pages   = {1516--1519},
  year    = {1972},
  doi     = {10.1103/PhysRevLett.28.1516}
}

@article{PhysRevA.77.032111,
  title = {Intrinsic relation between ground-state fidelity and the characterization of a quantum phase transition},
  author = {Chen, Shu and Wang, Li and Hao, Yajiang and Wang, Yupeng},
  journal = {Phys. Rev. A},
  volume = {77},
  issue = {3},
  pages = {032111},
  numpages = {5},
  year = {2008},
  month = {Mar},
  publisher = {American Physical Society},
  doi = {10.1103/PhysRevA.77.032111},
  url = {https://link.aps.org/doi/10.1103/PhysRevA.77.032111}
}
\end{document}